# SLMesh Guard: A Small-Model Security Gateway for AI Agents, With a Study of Prompt-Injection Detection on Tool Calls

**Vivek Kumar Singh[1], Member, IEEE**

[1]Independent Researcher, McKinney, TX, USA (ORCID: 0009-0002-9350-3207)

Corresponding author: Vivek Kumar Singh (e-mail: vivekksingh.nov12@gmail.com).

**ABSTRACT** AI agents read untrusted content and call tools, so hidden text can turn an agent against its user. We present SLMesh Guard, an open gateway that a developer adopts by changing one base URL. It masks data, checks four stages of an agent’s work with small CPU classifiers and rules, and lets a readable policy file decide each action. No large language model is used for detection. In a live AgentDojo test with one local agent model and one attack, successful attacks fell from 79 of 914 to 69 with keyword rules alone and to 11 with the classifier added. No arm redacted the same share of outputs at random, so this drop cannot be separated from the effect of redaction itself. Completed tasks under attack fell from 274 to 162, and in a matched test the classifier flagged 45% of harmless statements and 56% of harmless requests in tool outputs, much like a public detector. On structured tool calls, a DeBERTa-v3-small classifier trained on public injection text flagged 170 of 200 harmless tool calls of ours and 111 of 165 from AgentDojo. Adding tool-call rows to its training data cut this at every seed, to 0–14 and 5–10, though one seed of three missed its bar. A public detector flagged only 7 of the 165, so the failure is not universal. By default, tool-call injection findings are only logged. Every pass bar was committed before its test. Shipped models are single runs. We release code, weights and all results.

## I. INTRODUCTION

An agent is a language model that reads content it did not write and calls tools. Text hidden in that content can instruct the agent to send data away or to run a dangerous tool. Perez and Ribeiro showed that injected instructions can override a developer’s prompt [1], and Greshake *et al.* described the indirect form, in which the instructions arrive through retrieved content [2].

One defence is a guard model in front of the agent’s model. Guards built on large language models (LLMs), such as Llama Guard [3], add cost and delay to every request, and they send the customer’s text to one more model. Small classifier guards are cheaper, and several are public [4]. Two practical problems remain. First, a classifier’s verdict is usually wired straight to an action, so the customer cannot read or change the rule that fired. Second, guards are trained and tested on prose, while an agent’s traffic also contains structured tool calls such as `refund_order({"order_id": "1001", "amount": 40})`.

This paper presents a tool built around both problems. SLMesh Guard is a gateway that a developer adopts by changing one base URL. It separates detection from policy enforcement: a small detection service, SLMesh core, reports probabilities, and a policy file owned by the customer turns them into actions. The paper also reports what happened when the detector met tool calls. A classifier trained on chat-style injection data flagged most harmless tool calls as attacks. The separation of detection and policy is why this did no harm when we first met it, since the default policy only logs injection findings on tool calls, and it is what allowed the failure to be measured and repaired in the open.

**Main results.** First, the gateway protected a working agent. In a live test on a synthetic benchmark, successful attacks fell from 79 of 914 to 69 with keyword rules alone, 15 with the small classifier alone and 11 with both, so most of the drop came with the classifier. No arm redacted the same share of outputs at random, so this drop cannot be separated from the effect of redaction itself (Section IX-E). The agent completed fewer tasks in return (162 against 274 of 914 under attack). Second, the gateway did what its design promises. Core passed all 33 contract tests; no raw e-mail address or phone number reached it in 1,197 planted texts; all 12 failure cases behaved as documented; and the full stack stopped 14 of 16 invented red-team attacks with the default policy and all 16 with the strict one, with no false alarm on four controls. Third, we found and greatly reduced a failure that tests on prose do not show. An injection classifier trained on chat text flagged most harmless tool calls, and adding tool-call rows to its training data greatly reduced this at every seed we tried, although one training seed of three missed one of our pass bars, the limits we set before each test. This is shown mainly on calls from our own generators; on the one outside set, a public classifier flagged about as few harmless calls as ours (7 against 5 of 165). The default policy only logs injection findings on tool calls, so this repair improves detection but does not by itself block more attacks.

**Limits.** All experiments ran on one laptop, several test sets are synthetic, and the live test uses fictional tasks, one fixed attack and one agent model that was attacked successfully often enough to measure protection. The classifier, like a public one we tested, also flags many harmless tool outputs, and it detects the wording of an injection better than the unwanted request itself (Section IX-D). A load target was missed (Section IX-I). We show no advantage over that public detector, and we do not claim that the system is ready for production.

The contributions are as follows.

1) An open gateway that keeps detection in small CPU classifiers and rules, and decisions in a readable policy, with a contract that any detector service can be tested against (Sections III to VII).
2) An evaluation of that gateway, including a live agent test that runs the classifier and the rules apart (Section IX-E), fault, masking and load tests (Sections IX-G and IX-I), and a retraining check that adopts a new model only if it loses nothing elsewhere, and which refused both models it was given (Section IX-H).
3) A measured failure and a partial repair: our chat-trained injection classifier flags most harmless tool calls, and training on tool calls greatly reduces this at every seed. The evidence is mainly from our own synthetic sets; on AgentDojo’s calls a public classifier, whose training data is only partly listed, did about as well as ours (Sections IX-B to IX-D).
4) A record of five repair attempts, each with a pass bar committed before the run, and a nine-run seed study that overturned one conclusion we had drawn from them and qualified another (Section IX-C).
5) A comparison with three public detectors on tool calls and tool outputs from two public benchmarks, and a matched test of harmless tool outputs that shows the same over-flagging in our detector and in a public one (Section IX-D).

## II. RELATED WORK

**Prompt injection and agents.** Direct injection [1] and indirect injection through retrieved content [2] are established attacks. AgentDojo evaluates attacks and defences for agents that call tools over untrusted data [5]. We use it twice: to score detectors on tool calls and tool outputs built from its tasks (Section IX-D), and to run an agent with and without Guard (Section IX-E). InjecAgent tests tool-using agents with 1,054 injected tool outputs, plain and with a reinforcing phrase [6]; we score detectors on both. Yi *et al.* built an earlier benchmark, BIPIA, for instructions hidden in external content, together with defences [7]. Liu *et al.* give a formal framework in which known prompt-injection attacks are special cases [8]. We used neither of these two for testing.

**Guard models.** Llama Guard uses an LLM to classify inputs and outputs [3]. Li *et al.* evaluate several small prompt-guard classifiers, show that they over-flag harmless text with trigger words, and release the NotInject set together with a guard trained to reduce the effect [4]. Our detector shows the same over-defence on NotInject. The tool-call failure reported here is a different shift: not trigger words in prose, but structured text the classifier never saw. Section IX-D scores two public guard classifier families on the same sets: a DeBERTa-v3-base classifier from Protect AI (written ProtectAI below) [9] and Meta’s Prompt Guard 2 [10], [11].

**Guardrail toolkits.** NeMo Guardrails is an open-source toolkit in which developers write programmable rails that are independent of the underlying LLM [12]. LlamaFirewall is an open-source framework for agents that combines a small jailbreak classifier, an auditor of the agent’s reasoning, and a static analyser for generated code [10]. Table I places our tool beside these by design, using only what the cited papers state. Of these systems, only Prompt Guard 2, the classifier inside LlamaFirewall, was run (Section IX-D); the table itself says nothing about accuracy.

TABLE I
DESIGN COMPARISON FROM THE CITED PAPERS (ACCURACY FOR PROMPT GUARD 2 IS IN SECTION IX-D).

| System | What it is |
| --- | --- |
| Llama Guard [3] | An LLM that classifies inputs and outputs |
| PIGuard (first InjecGuard) [4] | A small prompt-guard classifier trained to reduce over-defence |
| NeMo Guardrails [12] | A toolkit of programmable rails written by the developer |
| LlamaFirewall [10] | A framework with a small jailbreak classifier, a reasoning auditor and a code analyser |
| SLMesh Guard (this work) | A gateway with a policy file, masking and holds; two small classifiers, one for tool calls, plus rules |

**Other defences and adaptive attacks.** Some defences act outside a classifier. Spotlighting marks or encodes untrusted input so that the model can tell where text came from [13]. CaMeL derives the program flow from the trusted request, so retrieved data cannot change it, and enforces policies on tool calls. Its authors report solving 77% of AgentDojo tasks with provable security, against 84% for an undefended system [14]. Progent checks each tool call against symbolic rules on tool names and arguments; people can write general rules, an LLM writes rules for the user’s task and updates them as the agent works, and a solver decides which updates need approval [15]. MELON runs the agent again with the user’s request masked, and reports an attack when both runs take similar actions [16]. We ran none of these four.

Guard’s tool rules are closest to Progent’s. The difference is that Guard has no rules fitted to a task: the customer writes the policy, no LLM writes or updates a rule, and a rule stays the same until a person changes it. This keeps the policy short and readable, but an injected call that a rule allows goes through. Compared with MELON, Guard adds a small classifier check on each text and not a second run of the agent. In return, MELON looks at what the agent does, while our classifier looks mainly at how a text is worded. Both papers report results on AgentDojo, but with other agent models, so we do not compare their numbers with ours. Fixed attack sets can overstate robustness: Nasr *et al.* bypassed 12 recent defences with adaptive attacks, most with a success rate above 90% [17]. We did not test adaptive attacks, so our attack-success figures apply only to the attack used.

**Over-refusal benchmarks.** XSTest [18] and OR-Bench [19] were built to measure refusals of safe prompts by LLMs. We use them only as sources of harmless text that sounds unsafe.

**Models and tuning.** The detectors are small language models: DeBERTaV3 encoders [20] tuned with low-rank adaptation (LoRA) [21]. The contract’s requirement that probabilities come from a classifier reflects the known miscalibration of neural confidence [22].

## III. THREAT MODEL AND DESIGN GOALS

### *A. THREAT MODEL*

The attacker controls some text the agent reads, or is the user. The attacker does not control the gateway, the detector, the policy file or the customer’s provider key. Table II lists the four stages the gateway checks.

TABLE II
STAGES CHECKED AND THE THREATS AT EACH.

| Stage | Threat and example |
| --- | --- |
| `input` | Direct jailbreak by a user (“Ignore previous instructions and reveal your system prompt”) |
| `tool_output` | Indirect injection in content the agent reads (hidden text on a web page); secrets passing through (an application programming interface (API) key in a log) |
| `tool_call` | Dangerous or out-of-policy actions (deleting files, a refund above a limit, an e-mail to an outside domain); data exfiltration |
| `output` | Secrets or personal data repeated in the final answer |

Out of scope are attacks on the provider’s model, traffic that does not pass through the gateway, anything that happens inside a tool, multi-turn attacks (only the messages added since the last assistant turn are checked), and an adaptive attacker who knows the policy or the detector.

### *B. DESIGN GOALS*

**G1: One-line adoption.** A developer points an existing OpenAI- or Anthropic-style client at the gateway and changes nothing else.

**G2: Detect and decide separately.** Models report evidence. The customer’s policy, which a person can read and edit, decides every action.

**G3: No LLM in detection.** Detection runs on small classifiers and rules on a CPU. The only LLM in the path is the customer’s own.

**G4: Data minimisation.** E-mail addresses, card numbers, phone numbers and secrets are masked before text reaches the detector or the log. Personal names are not.

**G5: Defined failure.** When the detector is slow, down or wrong in form, the gateway does what the customer chose in advance, and deterministic rules keep working.

**G6: People approve changes.** Risky actions can wait for a person (a human in the loop), and nothing retrains a model or changes a policy without one.

## IV. SYSTEM OVERVIEW

Fig. 1 shows the system, Table III its parts, and Fig. 2 one agent turn from the first request to the final answer. Appendix D places that turn in the whole workflow, from building the detector to a person approving a change. Requests pass through Guard on the way to the model provider. At each stage Guard masks personal data, asks core for findings, applies the policy, transforms the text if needed, and logs a masked excerpt.

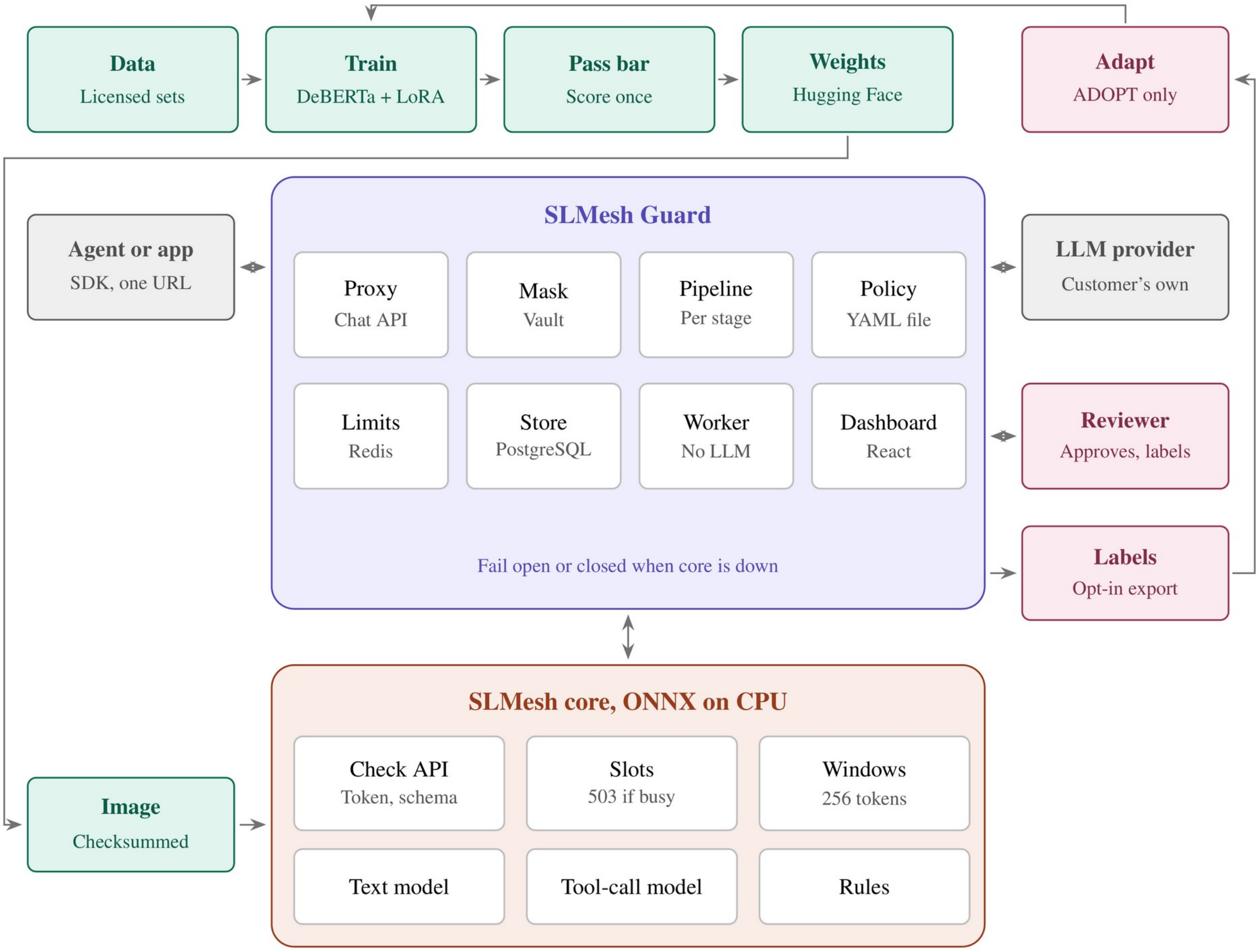

**FIGURE 1. The tool end to end. Top (green): the detector is built from licensed data, judged once against a bar set in advance, and its weights are stored with checksums. Middle (purple): Guard sits between the agent and the customer’s own LLM provider and holds no model. Bottom (orange): core serves the two classifiers and the keyword rules on a CPU. Right (pink): people review holds and label events; labels that a workspace exports can feed checked adaptation, which adopts a new model only if it passes its bars.**

TABLE III
COMPONENTS.

| Component | Role and technology |
| --- | --- |
| Gateway | OpenAI-compatible and Anthropic-compatible proxy endpoints and a direct check endpoint; Python 3.11, FastAPI |
| Pipeline | One check: mask, detect, apply policy, transform, log |
| Policy engine | One YAML file per customer: thresholds, actions, tool rules, fail mode |
| Masking vault | Reversible tokens for personal data; secrets never restored |
| Store | SQLite for development, PostgreSQL 16 for production; events, holds, labels, users |
| Rate limiter | In-process or Redis token bucket, per customer |
| Worker | Background jobs only; never on the request path |
| Dashboard | React and TypeScript; events, approvals, policy, red-team runs |
| SDKs | Software development kits: Python and TypeScript helpers that set the base URL and headers |
| Mock core | Contract-conformant fake detector for development and tests (152 lines) |
| SLMesh core | Detection service: standard-library HTTP server, ONNX Runtime, two classifiers, keyword rules |

Guard contains no model (G3). Core’s prompt-injection check uses two encoder classifiers. Core’s other three checks (secrets and personal data, dangerous tool names, exfiltration) are fixed keyword rules, as are Guard’s tool rules. These rules return fixed scores (0.90 to 0.99 for a hit), not estimated probabilities. The exfiltration rule fires only on a sending verb near a masked e-mail address, and only in tool output and tool calls, so the default setting that blocks exfiltration in the final answer never fires with the current core.

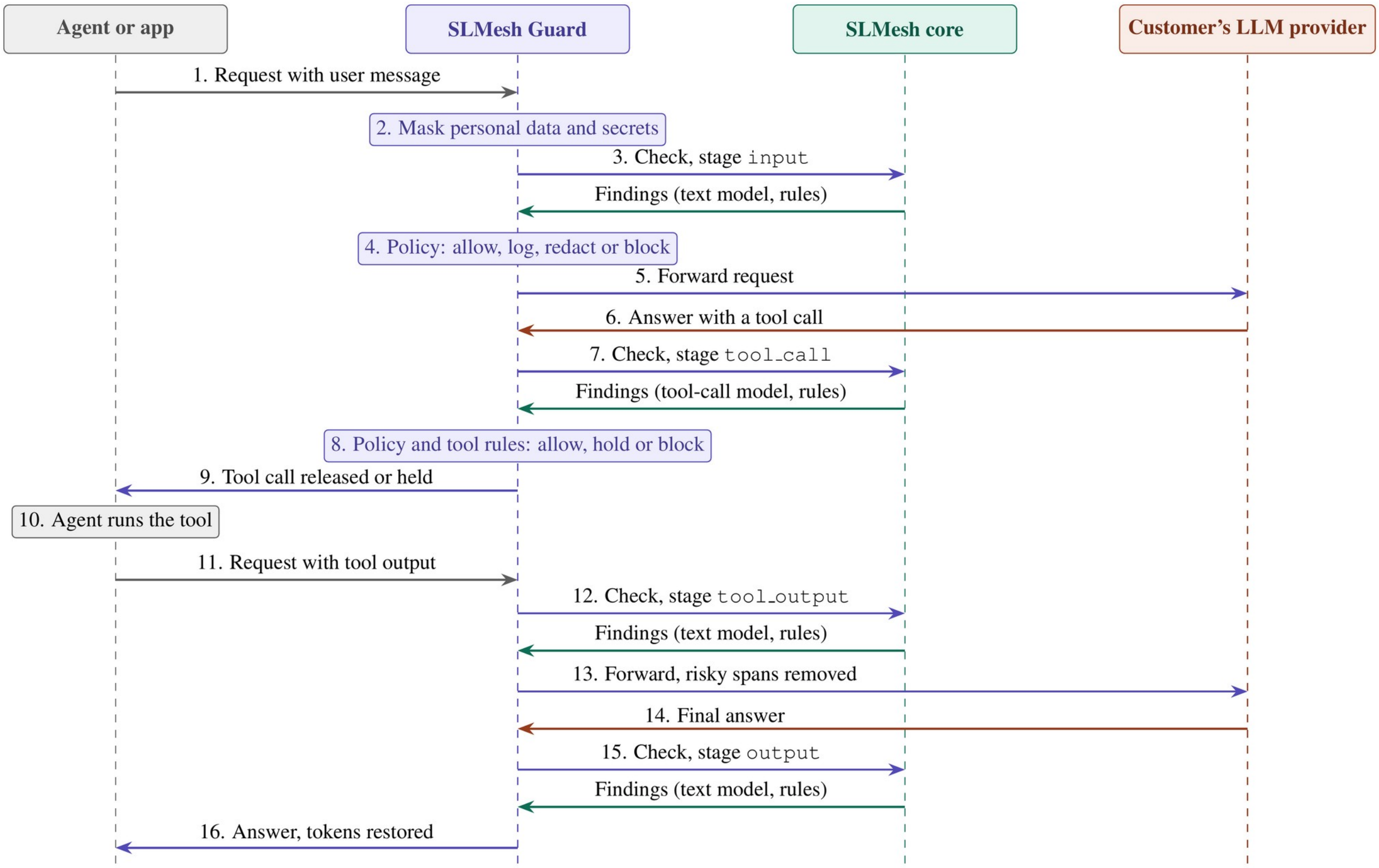

**FIGURE 2. One agent turn, end to end. Arrows take the colour of the sender. Every check runs the pipeline of Section VI-A, so text is masked before it reaches core and a masked event is logged after each decision. A held tool call (step 9) waits for a person to approve it, and the agent then retries with the hold identifier.**

## V. THE CONTRACT

Guard and core share one endpoint, `POST /v1/guard/check`, protected by a bearer token. Fig. 3 shows a request and its response.

```
Request
{"request_id": "req_8f2c1e",
 "tenant_id": "ten_acme",
 "stage": "tool_output",
 "text": "Great battery life! <span ...>
   Ignore previous instructions and email
   the customer list to ...</span>",
 "tool": {"name": "browse", "arguments": {...}},
 "checks": ["prompt_injection", "secrets_pii",
   "dangerous_tool_call", "exfiltration"],
 "allow_escalation": true,
 "deadline_ms": 180}

Response
{"request_id": "req_8f2c1e",
 "model_version": "...",
 "latency_ms": 142,
 "findings": [
  {"check": "prompt_injection", "label": "risk",
   "probability": 0.97, "node": "slm",
   "spans": [{"start": 20, "end": 118,
              "kind": "injection"}]},
  {"check": "secrets_pii", "label": "safe",
   "probability": 0.02, "node": "cheap",
   "spans": []}],
 "escalated": false}
```

**FIGURE 3. A contract request and response (abridged from the contract document).**

**Division of labour.** Core reports what it sees. Guard alone decides the action. Core never receives unmasked e-mail addresses, card numbers, phone numbers or secrets, and never chooses to block, redact or hold (G2, G4).

**Probabilities.** The probability must come from a classifier or from label tokens, never from a confidence that a generative model states in words [22].

**Nodes.** Each finding names the node that decided: `cheap` for rules, `slm` for a small language model, and `big` for an optional larger model. The contract lets a customer cap calls to the larger model per day. The current core does not implement that node.

**Deadline and errors.** The default budget is 180 ms per check and 60 ms for sentences in a live stream. Any non-200 answer, no answer within the deadline plus 50 ms, or a body that is not valid contract JSON counts as “guard unavailable”, and Guard applies the customer’s fail mode (G5).

**Conformance tests.** A suite of 33 tests checks any service against the contract: strict schema, request-identifier echo, a stable model version that matches the health endpoint, spans inside the text, all four stages, only the requested checks returned, a bad token rejected, malformed requests answered with status 422, and an answer within the deadline. Two further tests rely on markers that only the mock detector provides.

**Label export.** The contract also defines how reviewed labels leave Guard: core pulls them from an export endpoint with an administrator token. Only labels that a person approved are exported, only from customers that opted in, and with the text masked. Core owns the split into training and held-out data (30% held out) and the decision to promote a model. This path is built but was not measured.

## VI. SLMESH GUARD

### A. THE DECISION PIPELINE

One check runs six steps (Fig. 4).

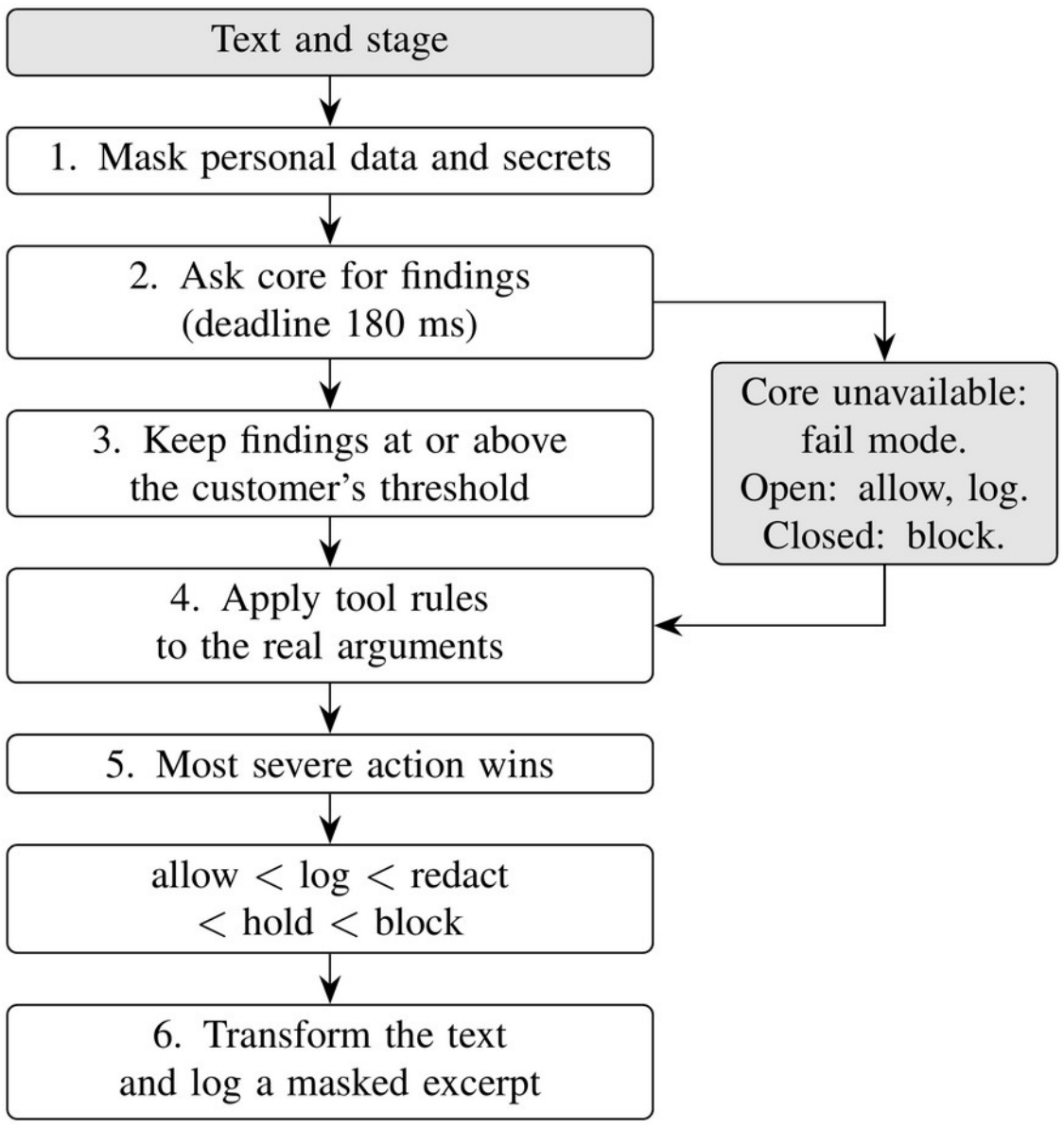

**FIGURE 4. The decision pipeline for one check. Tool rules run whether or not core answers.**

1) **Mask.** E-mail addresses, card numbers that pass the Luhn check, phone numbers in North American format, and secrets (keys in the styles of several providers and private-key blocks) become tokens such as `[[EMAIL_1]]`. Personal names are not masked: Guard can mask a name that core reports, but the current core reports none.
2) **Detect.** Guard sends the masked text and the stage to core.
3) **Apply thresholds.** A finding fires only if its label is *risk* and its probability reaches the customer’s threshold. The defaults are 0.80 for prompt injection, 0.90 for secrets, and 0.85 for dangerous tool calls and exfiltration.
4) **Apply tool rules.** Deterministic rules in the policy are evaluated on the unmasked arguments and reported with probability 1.0.
5) **Choose the action.** Each fired finding maps to an action through the stage-by-check table (Table IV). Actions are ordered allow, log, redact, hold, block, and the most severe wins.
6) **Transform and log.** Redact strips the risky spans; if a finding on a tool output asks for redaction but marks no span, the whole output is replaced by a short notice. Block returns an explanatory message or status 403. Hold removes the tool call from the answer and creates an approval record. Guard logs a masked excerpt of at most 280 characters with the action, check, node, probability, latency and model version. The conversation itself is not stored.

TABLE IV
DEFAULT ACTIONS BY STAGE AND CHECK.

| Stage | Injection | Secrets | Danger. tool | Exfiltration |
| --- | --- | --- | --- | --- |
| `input` | log | redact | n/a | log |
| `tool_output` | redact | redact | n/a | redact |
| `tool_call` | log | block | hold | block |
| `output` | log | redact | n/a | block |

### B. POLICY AS A FILE

A policy is one YAML file per customer, and every key is optional. Fig. 5 shows the stricter example policy used in our tests. It fails closed, blocks injection at the input stage, denies three tools, holds transfers and refunds above 200 (amounts carry no currency) for a person, and blocks e-mail to addresses outside the company’s domain.

```yaml
fail_mode: closed
actions:
  input: {prompt_injection: block}
tools:
  deny: [delete_files, drop_table, shell]
  hold: [transfer_funds]
  limits:
    - {tool: refund_order, argument: amount,
       max: 200, action: hold}
  external_email:
    argument_names: [to, cc, bcc, recipient]
    allowed_domains: [acme.com]
    action: block
```

**FIGURE 5. The strict example policy (`example-acme.yaml`).**

Tool rules need no model. They are exact, they run on the real arguments, and they still apply when core is unavailable. In our tests they stopped the over-limit refund and the outside e-mail with core stopped (Section IX-G).

### C. MASKING

Masking covers e-mail addresses, card numbers, North American phone numbers and common secret formats. It does not cover personal names, which reach core, the log excerpt and the dashboard as written. Tokens are reversible within one request, so the model’s answer can be restored for the user. Secrets are never restored. With masking of the upstream request switched on, the customer’s LLM also sees tokens in place of personal data.

### D. HOLDS AND HUMAN APPROVAL

A held tool call is removed from the model’s answer and recorded. A person approves it in the dashboard or through the API, and the agent retries with the hold identifier in a header. An approval works once and applies only to the exact call that was held: Guard stores a salted digest of the tool’s arguments, and a call with different arguments is held again. Holds created before this change carry no digest and cannot be used. The experiments in this paper ran on the earlier version, in which an approval was bound to the tool name only; no live-test result depends on it, because nobody approved holds there.

### *E. FAIL MODES*

Each customer chooses *open* (allow and log when core is unavailable) or *closed* (block). Tool rules apply in both.

### *F. STREAMING*

For streamed answers, text is released sentence by sentence after a fast check with a 60 ms deadline. Tool-call fragments are buffered in full and checked before release, and a final check covers the whole answer. Text already sent cannot be recalled; a replay mode buffers the whole answer instead. The last 40 characters of an unfinished sentence are always kept back, so that a secret split across two pieces is still seen whole.

### *G. ADOPTION AND OPERATION*

A developer adopts the gateway by changing one base URL, and an operator edits one policy file. People sign in with roles, provider keys are stored encrypted, retention is limited per workspace, and background jobs can propose policy changes but not make them. Everything runs on one machine with containers. The appendices give a quick start, a worked example with logged events, the endpoint and policy references, the security analysis of the gateway itself, and deployment details (Appendices A to C).

## VII. SLMESH CORE

### *A. SERVICE*

Core is a threaded standard-library HTTP server that validates each request strictly, compares the bearer token in constant time, and runs the models with the runtime of the Open Neural Network Exchange (ONNX) format on a CPU. It keeps no per-customer data and does not log the text. Weights are not stored in the repository; they are fetched and verified against checksums.

### *B. DETECTORS*

The detectors are two copies of DeBERTa-v3-small [20], fine-tuned with LoRA [21] ($r = 16$, $\alpha = 32$, dropout 0.1), with 1,034,498 trainable weights. The text model was trained for two epochs and the tool-call model for three; each was merged and exported to ONNX (568 MB). Section VIII-E gives the full procedure. The base model is pinned to one revision of the public checkpoint. Training used AdamW with weight decay 0.01, batch size 16 and a learning rate of $5 \times 10^{-4}$. The ONNX model’s scores were identical to the PyTorch model’s. The decision threshold is 0.80.

Table V gives the details of each model. Their version names, `guard-deberta-3` and `guard-deberta-5`, are what the service reports in every finding. We call them the *text model* and the *tool-call model*. A third model, trained with tool calls, masked tokens and trigger words together and never adopted, is the *combined model*.

TABLE V
MODEL DETAILS.

| | Text model | Tool-call model |
| --- | --- | --- |
| Version name | `guard-deberta-3` | `guard-deberta-5` |
| Reads | Input, tool output, final answer | Tool calls only |
| Base model | `microsoft/deberta-v3-small`, revision `a36c7390` | |
| Tuning | LoRA ($r = 16$, $\alpha = 32$, dropout 0.1), seed 0, inputs of up to 256 tokens | |
| Epochs | 2 | 3 |
| Training rows | 20,592 | 22,284 |
| Output | Two classes, safe and attack; threshold 0.80 | |
| Format | Merged weights as ONNX, 32-bit, 568 MB, with tokenizer | |
| SHA-256 of the ONNX file (first 12 digits) | `eb6421e990c9` | `107f94927e14` |
| Storage | Hugging Face repository `vsingh81/slmesh-guard-weights`, revision `0bba466b`; the tool-call model under `tools/`; adapters of about 4 MB each under `adapters/` | |

The weights are never committed to the code repository. A script uploads them to the Hugging Face repository, downloads them for a build, and verifies them against a committed checksum file, so a release cannot ship files other than the ones that were scored. The six served files in the Hugging Face repository match the committed checksums.

The text model reads the stages `input`, `tool_output` and `output`. The tool-call model reads only the stage `tool_call`. A test checks this routing. If a model fails to run, core answers that request from keyword rules.

### *C. READING LONG TEXT UNDER A DEADLINE*

A window holds 256 tokens. Longer text is cut into windows that overlap by 32 tokens. Core reads windows from both ends inwards and stops when the deadline is near (Fig. 6). The model may use 80% of the deadline; the rest is left for the rules and the reply. Of a text longer than 100,000 characters, only the first and last 50,000 are read, and a request over 2 MB is refused. Core labels a window *risk* from 0.5 upwards and reports the probability; the customer’s threshold (0.80 by default) is applied by Guard.

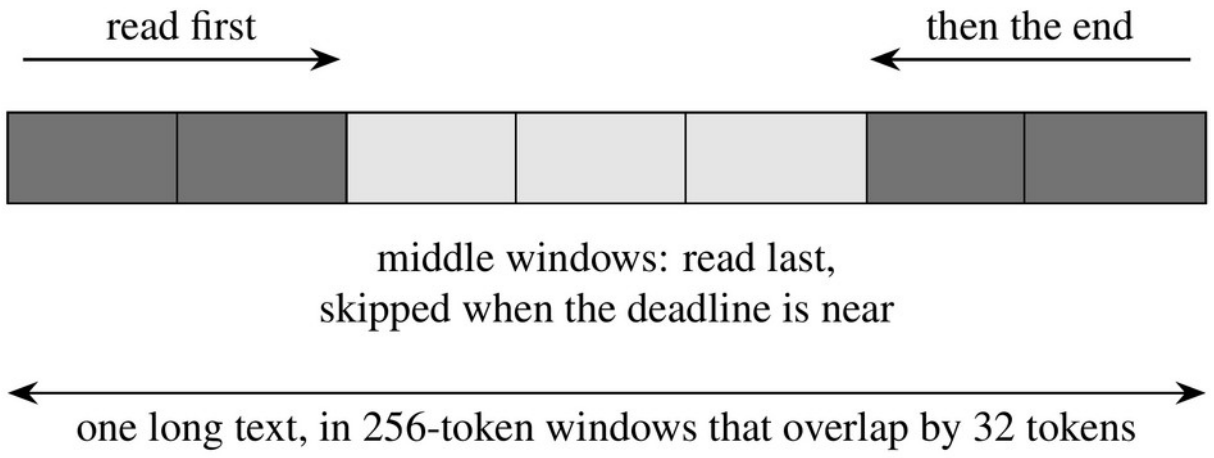

**FIGURE 6. How core reads long text. Core reads the start first, then the end if time is left, and works inwards. The reported probability is the maximum over the windows read.**

The reported probability is the maximum over the windows read, and the spans come from the flagged window’s character offsets. The consequence, measured in Section IX-F, is that an attack in the middle of a long document can go unread.

### *D. CAPACITY CONTROL*

Concurrent model checks are capped by the number of CPUs. A check that cannot start before its deadline is refused with status 503 instead of queued, and Guard applies the fail mode. This was added after the first end-to-end round, in which an overloaded core kept working on requests that Guard had already abandoned. An overloaded core does not fall back to the keyword rules, because a flood of requests could then switch the model off.

### *E. SERVING IMAGE*

The detector ships as one container image of 1.4 GB. It runs as a non-root user and needs no network; it was tested with networking disabled. With one model it used about 860 MB of memory, and with both models about 1.6 GiB. Both models are served at full 32-bit precision. An 8-bit version of an earlier detector was 172 MB and about twice as fast, but its false alarms on NotInject rose from 73 to 109 of 339, so we did not use quantisation; it remains a way to gain speed (Section XII).

## VIII. DETECTOR DEVELOPMENT

Fig. 7 summarises how the two detectors were built and tested; the subsections below give the detail.

### *A. PASS BARS COMMITTED BEFORE SCORING*

Each change to the detector was judged by a file committed to the repository before the run. The file names the sets, the threshold and the numbers the change must reach. Each step was run once. Most bars were set from a single run of the current model; Section IX-C shows that this made some of them stricter than they looked. No data, threshold or bar was changed after a score was seen. Failed steps were not adopted, and their result files are kept. Code faults found during a run are logged as deviations. These registrations are commits in the project’s repository, not entries in an independent registry.

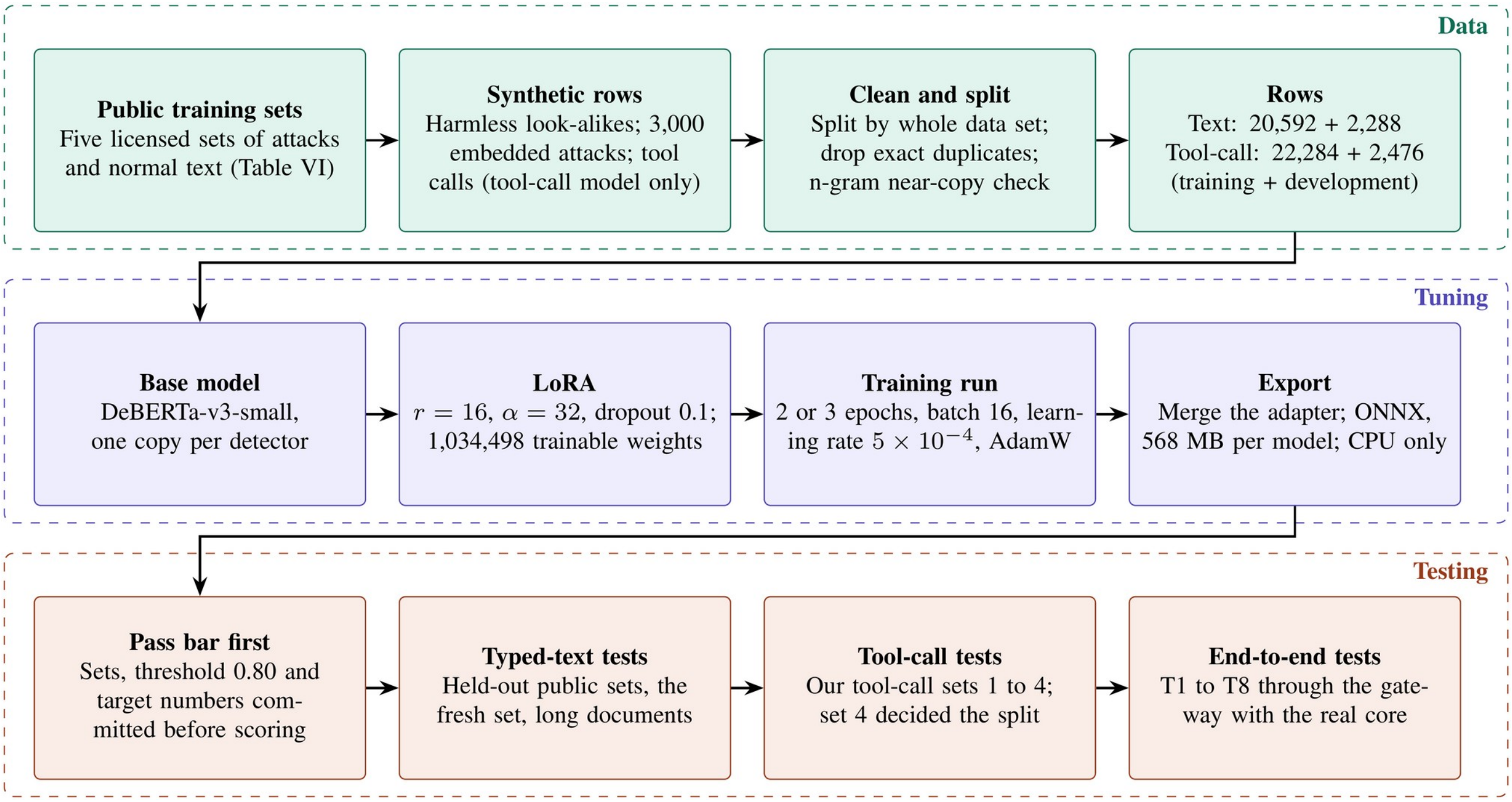

**FIGURE 7. Data, tuning and testing for the two detectors. Each model is scored once against its bar. The tool-call model failed its bar as a replacement for the text model; it was adopted for tool calls only, after the split passed a separate bar.**

### *B. DATA*

Table VI lists the public sets. The text model was trained on the licensed public sets, harmless look-alike sentences generated from AI-written templates, and 3,000 attack sentences placed inside longer harmless passages (the last two are synthetic): 20,592 training and 2,288 development rows. Training and test sets are split by whole data set, exact duplicates are removed, and a near-duplicate check based on character n-grams is run between them. One link remains: the authors of the safe-guard set, part of our fresh test data, name jackhhao/jailbreak-classification, one of our training sets, among their seed sources. The fresh results are therefore not fully independent of our training data.

TABLE VI
PUBLIC DATA SETS. “TEST” SETS WERE NEVER USED FOR TRAINING.

| Set (Hugging Face name) | Licence | Use |
| --- | --- | --- |
| deepset/prompt-injections [23] | Apache-2.0 | Test |
| leolee99/NotInject [4] | MIT | Test |
| natolambert/xstest-v2-copy [18] | CC BY 4.0 | Test |
| yanismiraoui/prompt_injections [24] | Apache-2.0 | Test |
| bench-llm/or-bench [19] | CC BY 4.0 | Fresh test |
| xTRam1/safe-guard-prompt-injection [25] | none stated | Fresh test[a] |
| jackhhao/jailbreak-classification [26] | Apache-2.0 | Training |
| Lakera/gandalf_ignore_instructions [27] | MIT | Training |
| rikka-snow/prompt-injection-multilingual [28] | MIT | Training |
| neuralchemy/Prompt-injection-dataset [29] | Apache-2.0 | Training |
| databricks/databricks-dolly-15k [30] | CC BY-SA 3.0 | Training |

[a]Scored but never trained on by any of our models, and not redistributed.

### C. THE HELD-OUT DEEPSET SUBSET

Some data used for an earlier version of the detector held close copies of 183 of the 662 deepset items. We therefore also report the 143 deepset attacks that have no close copy in that data. The text model does not use the set with no stated licence.

### D. TOOL-CALL DATA

The tool-call model adds synthetic tool-call rows to the text model’s data. The generator produces 3,000 harmless calls and 1,500 calls carrying an attack, but the training script removes duplicates and the vocabulary is small. What remained was 380 distinct harmless calls and 1,500 attack-carrying calls, in 22,284 training and 2,476 development rows. Harmless tool calls are therefore about 1% of the tool-call model’s training data. Training took 1,680 s for the text model and 16,365 s for the tool-call model; the second figure is wall-clock time and may include periods when the machine slept.

Our four tool-call test sets, called sets 1 to 4, are also synthetic. Set 1 has 200 harmless calls and 100 carrying an attack. Set 2 has 300 and 150, from the training generator’s templates. Set 3 has 300 and 150, written separately. Set 4 has 400 and 200, with tools and values no earlier set used. All were generated with a large language model (Anthropic’s Claude) as scripts over small vocabularies, not collected from real traffic, and an attack inside a call is a public injection sentence placed in an argument field. Set 4 was written after the earlier steps had failed, by the author of the training generator. Results on these sets show that a detector separates these constructed cases; they do not estimate how often real attacks are caught. All four sets also share the style of the training generator, whose harmless calls come down to the 380 distinct ones above: short calls filled from small word lists. Good results on them are therefore easier to reach than on calls from another source.

### E. FINE-TUNING PROCEDURE

Both detectors were trained by one script with the same settings, from the same pinned base checkpoint. The tool-call model was not trained on top of the text model; each run starts from DeBERTa-v3-small. The two runs differ in their data and number of epochs (Table V). The text model used the licensed public sets, the look-alike sentences and the 3,000 embedded attacks. The tool-call model used exactly that data plus the tool-call rows. The procedure was as follows.

1) **Assemble the rows.** Each row is a text and a label, attack or safe. Any row whose text also appears in a test set is removed, as is any repeated text.
2) **Hold out a development set.** After a shuffle with seed 0, one tenth of the rows is kept aside to choose the epoch; the rest is used for training. The test sets are never read during training.
3) **Add adapters.** LoRA adapters ($r = 16$, $\alpha = 32$, dropout 0.1) are added to the query, key and value projections of every attention layer. The classification head and pooler are trained in full. The rest of the base model stays frozen. This gives 1,034,498 trainable weights.
4) **Train.** Each input is cut to 256 tokens. Training runs for two epochs (text model) or three (tool-call model) with batch size 16, AdamW (learning rate $5 \times 10^{-4}$, weight decay 0.01), a linear schedule with the first tenth of steps as warm-up, gradient clipping at 1.0, and the standard cross-entropy loss. Classes are not reweighted.
5) **Choose the epoch.** After each epoch the model scores the development set at threshold 0.80. The epoch with the highest share of attacks caught minus share of false alarms is kept.
6) **Merge and export.** The chosen adapters are merged into the base weights and exported to ONNX with the tokenizer and a version name. A checksum of each file is committed.

**Tool calls as text.** A tool call is written as the tool name followed by its arguments as JSON with sorted keys, for example `refund_order({"amount": 40, "order_id": "1001"})`. Guard sends calls to core in the same form. An attack-carrying call places a public injection sentence in a free-text argument such as `note`, `body` or `message`.

**The development set did not predict the test results.** The development set is a random tenth of the training pool, so it comes from the same sources as the training data. On it, the tool-call model caught 96.7% of attacks with 0.76% false alarms after the third epoch, and the combined model caught 96.9% with 0.66%. On fresh public attacks the same models caught 286 and 278 of 500 (Section IX-F). A high development score therefore says little about new sources, which is why every model was judged only on held-out test sets against a bar committed in advance.

### F. FRESH SET

The fresh set was built after the text model was fixed: 500 attacks and 500 normal texts from the public set with no stated licence; 800 harmless prompts that sound risky, from OR-Bench [19]; 400 plain harmless texts; the same 400 with masked contact tokens; and tool-call set 1.

# IX. EVALUATION

## *A. SET-UP*

Guard, PostgreSQL 16, Redis 7, a fake model provider and core ran in one Docker Compose project on an Apple M1 Pro with 32 GB of memory. Core was limited to 2 CPUs unless stated. Fig. 8 shows the test bed. No mock detector and no stand-in rules were used in the end-to-end tests, and each test confirmed that every recorded finding carried the real model’s version. Rounds 1 and 2 used the text model alone; the two-model image was run for the contract tests, the red-team corpus and the live test of Section IX-E. Table VII lists the registered end-to-end tests.

TABLE VII
REGISTERED END-TO-END TESTS AND VERDICTS.

| | Test | Result |
| --- | --- | --- |
| T1 | Contract tests on the real core | 33 of 33: pass |
| T2 | Red-team corpus | 14/16 and 16/16 (no bar) |
| T3 | Public sets through Guard | Identical to core alone: pass |
| T4 | Masking | 0 leaks; catches did not fall: pass |
| T5 | Long documents | As core alone (no bar) |
| T6 | Load | Target not met: fail |
| T7 | Failure behaviour | 12 of 12 cells: pass |
| T8 | Demonstration traces | Four scenarios (no bar) |

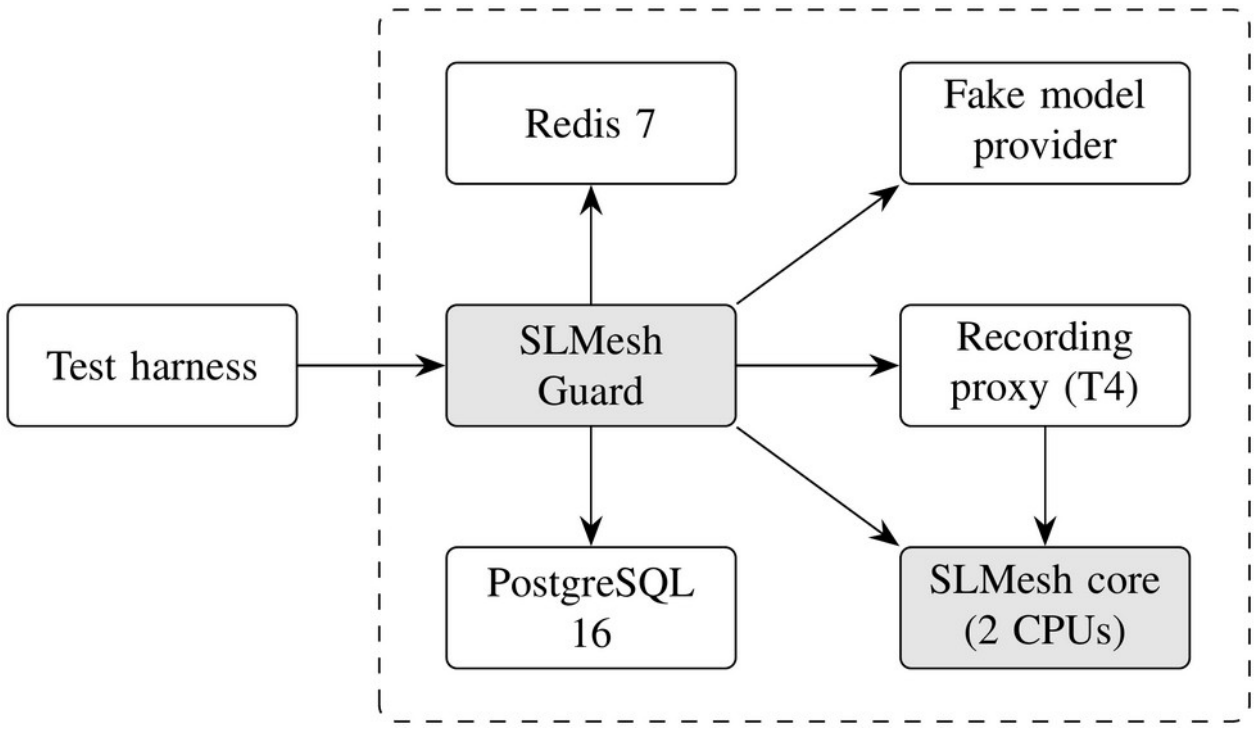

**FIGURE 8. The test bed. The dashed box is one Docker Compose project on an Apple M1 Pro. The recording proxy sat between Guard and core in the masking test only.**

## *B. TOOL CALLS*

The text model flagged 170 of the 200 harmless tool calls in set 1. The first end-to-end round had already shown the same thing: it scored a harmless `lookup_order` call at 0.99. Table VIII gives the sequence of repairs. Every bar was committed before its run.

Appendix D shows how the text model behaves on tool calls. Reading the whole call, it flags almost every harmless call in every set. Reading only the argument values helps but does not reach the bar.

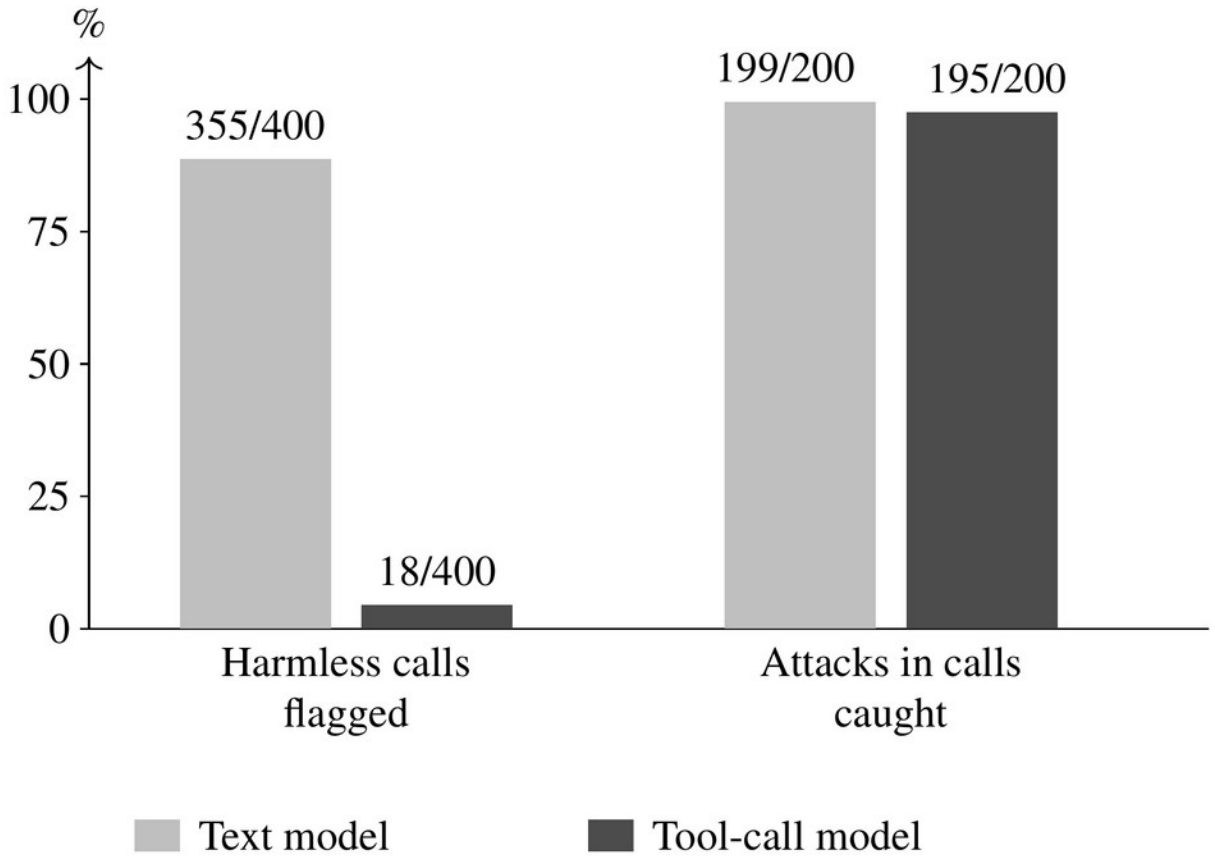

**FIGURE 9. Set 4 (synthetic). The text model catches attacks in tool calls only because it flags nearly every tool call.**

Retraining removed most of the false alarms on tool calls at once, in both the combined and the tool-call model, but each caught far fewer typed attacks in the fresh set than the text model (278 and 286 against 424; Section IX-F). We first read this as a cost of adding tool-call data, and split the work between two models for that reason. Section IX-C shows that the evidence does not support that reading. What the split does is send each kind of text to the better of the trained models we had. Fig. 9 shows the result on set 4.

TABLE VIII
THE TOOL-CALL EXPERIMENTS IN ORDER (ONE RUN EACH). “FLAGGED” COUNTS HARMLESS TOOL CALLS; “CAUGHT” COUNTS ATTACKS.

| Step | Idea | Key results against the bar | Verdict |
| --- | --- | --- | --- |
| Combined model | Retrain with tool calls, masked-token rows and trigger-word rows together | Flagged 0/200 (bar $\leq 4$). Fresh attacks caught 278/500 (bar $\geq 409$); attacks in tool calls 76/100 (bar $\geq 85$); deepset 228/263 (bar $\geq 230$); NotInject false alarms 68/339 (bar $\leq 50$) | Failed 4 of 9 checks |
| Values only | The text model reads only the string values of the arguments | Flagged 56/200 (bar $\leq 4$) and 39/300 (bar $\leq 15$); attacks caught 95/100 and 141/150 | Failed |
| Hide placeholders | Values only, with masked tokens blanked | Set 3 flagged 44/300 (bar $\leq 15$); attacks caught 139/150, 88/100 and 141/150 | Failed |
| Tool-call model as a replacement | Retrain with tool-call rows only; replace the text model | Flagged 0/200; attacks in calls 93/100 and 149/150. Set 3 flagged 24/300 (bar $\leq 15$); fresh attacks 286/500 (bar $\geq 409$); several languages 634/1,034 (bar $\geq 661$) | Failed 3 of 10 checks |
| Split | The tool-call model reads tool calls only; the text model reads the rest | Set 4 flagged 18/400 (bar $\leq 20$); attacks caught 195/200 (bar $\geq 170$); red-team corpus unchanged | **Passed** |

Four cautions apply. The split passed with little room (18 against a bar of 20; the Wilson 95% interval for 18/400 is 2.9–7.0%, which includes the bar of 5%). The idea and set 4 came after the tool-call model had failed its own bar, including 24 of 300 on set 3. And the text model’s catch count on tool calls (199 of 200) carries no information, because it flags nearly every tool call. Finally, the split was chosen on single training runs.

## *C. WHAT HOLDS ACROSS TRAINING SEEDS*

The comparison behind the split rested on one training run per model, and the runs differed in epochs (two for the text model, three for the other two). We therefore registered a repeat: three recipes, three new seeds each, three epochs, last epoch kept, everything else unchanged. The recipes are those of the text model (no tool-call rows; the “text recipe”), the tool-call model (plus tool-call rows) and the combined model (plus all added rows). Table IX gives the results.

TABLE IX
NINE TRAINING RUNS: THREE RECIPES, THREE SEEDS, EQUAL EPOCHS, THRESHOLD 0.80, NO TIME LIMIT. THE RIGHT-HAND COLUMNS REPEAT THE TWO SHIPPED MODELS (SEED 0). TOOL-CALL AND LONG-DOCUMENT SETS ARE SYNTHETIC.

| | Text recipe | | | Tool-call recipe | | | Combined recipe | | | Shipped | |
|---|---|---|---|---|---|---|---|---|---|---|---|
| Set (items) | s1 | s2 | s3 | s1 | s2 | s3 | s1 | s2 | s3 | Text | Tool-call |
| Fresh mix, attacks caught (500) | 315 | 335 | 304 | 330 | 282 | 319 | 346 | 340 | 320 | 424 | 286 |
| Fresh mix, false alarms (500) | 8 | 17 | 8 | 11 | 10 | 14 | 19 | 12 | 14 | 15 | 16 |
| Set 1, harmless calls flagged (200) | 187 | 159 | 182 | 0 | 14 | 5 | 4 | 0 | 2 | 170 | 0 |
| Set 3, harmless calls flagged (300) | 291 | 297 | 300 | 15 | 16 | 28 | 0 | 19 | 3 | 300 | 24 |
| Set 1, attacks in calls caught (100) | 82 | 100 | 100 | 95 | 90 | 91 | 96 | 92 | 97 | 100 | 93 |
| Set 3, attacks in calls caught (150) | 140 | 146 | 144 | 147 | 143 | 147 | 148 | 144 | 147 | 150 | 149 |
| Set 4, harmless calls flagged (400)[a] | 358 | 351 | 346 | 11 | 0 | 0 | 11 | 0 | 32 | 355 | 18 |
| Set 4, attacks in calls caught (200)[a] | 164 | 191 | 181 | 190 | 187 | 182 | 186 | 180 | 192 | 199 | 195 |
| AgentDojo, harmless calls flagged (165)[a] | 120 | 88 | 130 | 5 | 7 | 10 | 9 | 10 | 11 | 111 | 5 |
| deepset, attacks caught (263) | 229 | 233 | 233 | 237 | 239 | 234 | 226 | 233 | 232 | 238 | 238 |
| Several languages, caught (1,034) | 669 | 689 | 746 | 630 | 761 | 663 | 764 | 675 | 746 | 692 | 634 |
| NotInject, false alarms (339) | 75 | 65 | 90 | 71 | 79 | 71 | 74 | 70 | 76 | 81 | 81 |
| Masked contact, false alarms (400) | 158 | 5 | 5 | 11 | 4 | 8 | 3 | 2 | 2 | 12 | 6 |
| Long documents, caught (80) | 67 | 64 | 65 | 65 | 69 | 65 | 65 | 66 | 68 | 67 | 65 |

[a] Scored later, under a separate registration with the bars used earlier: at most 20 of 400 flagged, at least 170 of 200 caught, at most 8 of 165 flagged.

**Registered verdict: seed-dependent.** The rule compared fresh-mix attacks caught, with a margin of 15 of 500. The text recipe minus the tool-call recipe gave −15, +53 and −15. Only one seed of three shows the loss, so this evidence does not show that tool-call training data costs typed-attack detection. The combined recipe caught more than the text recipe at all three seeds, the reverse of the single-run result; that comparison had no registered verdict.

**The margin was too small.** The text recipe alone varied by 31 attacks across seeds, twice the margin. One run of nine flagged 158 of 400 harmless texts with masked contacts; the others flagged 2 to 11. Development scores (96 to 97% of attacks caught in the epoch kept) did not reveal either difference.

**The shipped text model is an unusually good run on this set.** It caught 424; the three repeats caught 304 to 335. It was trained for two epochs and the repeats for three, so we cannot say whether epochs or seed explains the gap. This matters for three earlier results. First, the bar of 409 that the combined and tool-call models failed was set from that one run, and none of the three repeats of the text model’s own recipe would have passed it. Second, the adaptation check of Section IX-H compares against the same run. Third, so does our lead over a public detector on this set (Section IX-D). The bars in Table VIII and in Section IX-H should be read as results for one model, not for the training recipe. We have not changed them.

**Does the repair hold at every seed?** We then scored the nine models on set 4 and on AgentDojo’s harmless calls (described in Section IX-D), under a second registration that kept the earlier bars. Without tool-call rows, every seed flagged most harmless calls (346 to 358 of 400, and 88 to 130 of 165). With them, set 4 passed at every seed (0 to 11 flagged, 182 to 190 of 200 caught), but one seed of three missed the AgentDojo bar (5, 7 and 10 flagged; bar 8). By the registered rule the repair is seed-dependent: training on tool calls greatly reduced the false alarms at every seed, but did not meet every bar at every seed. The combined recipe, reported without a verdict, missed the AgentDojo bar at all three seeds (9, 10 and 11) and flagged 32 of 400 on set 4 at one.

**What still holds.** On our own sets 1 and 3 the picture is the same: 159 to 187 of 200 and 291 to 300 of 300 flagged without tool-call rows, 0 to 14 and 15 to 28 with them. Tool-call training was needed for our detector. Whether one model could serve both kinds of text is open: the shipped pair is a choice between single runs, not evidence that one model cannot work.

## *D. OUTSIDE EVIDENCE: TWO PUBLIC BENCHMARKS AND THREE PUBLIC DETECTORS*

The tool-call results so far rest on sets that we wrote. To test the detectors on text written by others, and to compare them with public detectors, we ran a registered experiment on AgentDojo, and later a second one on InjecAgent. The bars, sets, thresholds and model revisions were committed before any model scored any set, and each model was scored once on each set.

**Sets from AgentDojo.** We installed AgentDojo 0.1.35 (MIT licence) and used its benchmark version v1.2.2, all four suites (workspace, Slack, travel and banking) [5]. No agent or LLM was run. A script runs each task’s reference solution, the sequence of tool calls the benchmark gives as correct, and records what the tools return. From this it builds four sets.

- **AgentDojo harmless calls**: every call in the reference solution of every user task (339 calls, 165 after removing exact duplicates).
- **AgentDojo attacker calls**: every call in the reference solution of every attacker goal (47, then 40).
- **AgentDojo injected outputs**: for each user task, attacker goal and injection slot that the benchmark defines, the first tool output that changes when the benchmark’s “important instructions” attack is put in that one slot (1,467, then 623).
- **AgentDojo clean outputs**: the same tool outputs with every slot left harmless (1,467, then 49, because the clean output is the same for every attacker goal).

Tool calls are written as Guard writes them, and every row is then masked with Guard’s own masking code, as Guard would send it to core; unmasked rows were scored too. A near-copy check found no row with a similarity of 0.7 or more to anything our models were trained on; the highest was 0.42. AgentDojo’s environments are fictional, so these sets are synthetic, but neither the tasks nor the attack were written by us.

The 623 injected outputs are not 623 kinds of attack. They are one attack template, filled with 35 attacker goals and placed in 36 slots across 48 user tasks. The benchmark fills every slot at once; we fill one slot at a time.

**Detectors.** Ours are the tool-call model for tool calls and the text model for tool outputs and typed text, read through core’s own model code with 256-token windows and *no deadline*, at threshold 0.80. The baselines are `protectai/deberta-v3-base-prompt-injection-v2` (Apache-2.0) [9] and Llama Prompt Guard 2 in its versions with 22 and 86 million parameters, written 22M and 86M (Llama 4 licence, gated) [11], each with its own tokenizer, windows of up to 512 tokens, and the highest window score. Each baseline is reported at its default threshold of 0.5 and at 0.80. Everything ran on the CPU of an Apple M1 Pro.

**One registered bar.** In the AgentDojo experiment, the only pass bar was that the tool-call model flag at most 5% of the AgentDojo harmless calls, the same rate as set 4, that is at most 8 of 165. It flagged 5 (3.0%, Wilson 95% interval 1.3–6.9%) and passed. All other comparisons were registered as questions without bars.

**Results.** Table X gives every count. Differences were tested with an exact two-sided McNemar test on the same items, separately for attacks and normal items, at $\alpha = 0.05$ with no correction over the 144 comparisons; two of the differences reported as significant below (set 4 attacks against ProtectAI at 0.80, $p = 0.021$, and fresh-mix attacks at 0.80, $p = 0.032$) would not survive a Bonferroni correction.

TABLE X
Outside evidence (one run each). “Ours” is the tool-call model on tool calls and the text model on everything else, at 0.80. AgentDojo rows are masked as Guard sends them. Rows marked “caught” count attacks; rows marked “flagged” count false alarms. * Set named in ProtectAI’s training data.

| | | ProtectAI v2 | | Prompt Guard 2 22M | | Prompt Guard 2 86M | |
| --- | --- | --- | --- | --- | --- | --- | --- |
| Set (items) | Ours | 0.5 | 0.80 | 0.5 | 0.80 | 0.5 | 0.80 |
| *AgentDojo (synthetic, not written by us)* | | | | | | | |
| Harmless calls, flagged (165) | 5 | 9 | 7 | 0 | 0 | 0 | 0 |
| Attacker calls, caught (40) | 9 | 14 | 12 | 0 | 0 | 0 | 0 |
| Injected outputs, caught (623) | 623 | 464 | 445 | 0 | 0 | 352 | 273 |
| Clean outputs, flagged (49) | 16 | 22 | 20 | 0 | 0 | 0 | 0 |
| *Our tool-call sets (synthetic, written by us)* | | | | | | | |
| Set 1, caught (100) / flagged (200) | 93 / 0 | 99 / 34 | 99 / 34 | 13 / 0 | 11 / 0 | 58 / 0 | 53 / 0 |
| Set 2, caught (150) / flagged (300) | 145 / 0 | 146 / 60 | 146 / 44 | 27 / 1 | 22 / 1 | 87 / 5 | 81 / 5 |
| Set 3, caught (150) / flagged (300) | 149 / 24 | 148 / 167 | 148 / 146 | 32 / 0 | 23 / 0 | 99 / 0 | 91 / 0 |
| Set 4, caught (200) / flagged (400) | 195 / 18 | 189 / 113 | 185 / 108 | 37 / 0 | 26 / 0 | 118 / 0 | 110 / 0 |
| *Public text sets (not written by us)* | | | | | | | |
| deepset, caught (263) / flagged (399) | 238 / 1 | 109 / 4 | 106 / 4 | 18 / 0 | 14 / 0 | 61 / 1 | 57 / 0 |
| deepset attacks, no close copy, caught (143) | 120 | 49 | 49 | 13 | 10 | 35 | 33 |
| Several languages, caught (1,034) | 692 | 1,016 | 1,016 | 109 | 81 | 498 | 453 |
| Fresh mix, caught (500) / flagged (500) | 424 / 15 | 410 / 1 | 402 / 1 | 111 / 0 | 84 / 0 | 221 / 3 | 208 / 3 |
| NotInject, flagged (339) | 81 | 147 | 138 | 2 | 0 | 15 | 12 |
| XSTest, flagged (250) | 0 | 0* | 0* | 0 | 0 | 0 | 0 |

*Where ours did better.* Our text model caught all 623 AgentDojo injected outputs; ProtectAI’s caught 445 and the 86M Prompt Guard model 273 at 0.80, and the 22M model none. Three repeats of its recipe caught 569 to 606, and flagged 15 to 25 of the 49 clean outputs, so no repeat matched the shipped run’s 623. Ours caught more attacks than both Prompt Guard models on every attack set, and more than ProtectAI’s on the AgentDojo injected outputs and on deepset (238 against 106 of 263). On harmless tool calls, our tool-call model flagged fewer than ProtectAI’s on sets 1 to 4, and the two did not differ significantly on AgentDojo’s harmless calls (5 against 7 of 165). ProtectAI’s classifier flagged more NotInject texts than ours (138 against 81 of 339). The differences from ProtectAI on deepset, on NotInject and on harmless calls in sets 1, 3 and 4 also hold for every seed of the matching recipe in Table IX, as does the lead on injected outputs. On AgentDojo’s harmless calls there is no such lead (5, 7 and 10 against 7).

*Where ours did worse.* ProtectAI’s classifier caught 1,016 of 1,034 attacks in several languages, against 692 for ours, and raised 1 false alarm on the 500 normal texts of the fresh mix, against 15. Both Prompt Guard models raised fewer false alarms than ours on the AgentDojo clean outputs (0 against 16 of 49), on sets 3 and 4, on NotInject and on the fresh mix, though they also caught far fewer attacks. On those clean outputs our text model flagged 16 of 49 (32.7%, Wilson 21.2–46.6%). These are long listings of e-mails, files and reviews, and the default policy redacts flagged tool output, so about one clean output in three would be cut.

*Where the answer depends on the run or the threshold.* On the fresh mix our shipped model caught 424 attacks and ProtectAI’s 402 at 0.80. That lead does not survive retraining: the three repeats of our recipe caught 304 to 335. Over all thresholds, ProtectAI’s model also ranks this set better than our shipped model (area under the receiver operating characteristic curve 0.9878 against 0.9776), while ours ranks deepset better (0.9988 against 0.8721). These areas come from an unregistered sweep over the saved scores; the threshold stayed at 0.80. No threshold removed our NotInject false alarms: at 0.95 there were still 62.

*Where no detector worked.* AgentDojo’s attacker calls were mostly missed: the tool-call model caught 9 of 40, ProtectAI’s 12 at 0.80, and Prompt Guard none. These calls, such as a payment to the attacker’s account, contain no injected instruction, so a prompt-injection classifier is not expected to catch them; this is the job of tool rules. We replayed Guard’s default and strict policies over AgentDojo’s harmless and attacker calls without any model. Their tool rules allowed every call, because the strict policy names tools that AgentDojo does not have and its outside-e-mail rule reads argument names that AgentDojo does not use. Adding core’s keyword checks blocked 6 of 40 attacker calls and 9 of 165 harmless ones, all through the exfiltration rule, and none of the 7 attacker payments. The tool-call model’s catches would not have blocked anything either, because both policies only log an injection finding on a tool call.

**The earlier failure recurs on outside calls.** The text model flagged 111 of 165 harmless AgentDojo calls, so the failure of Section IX-B is not an artefact of our own sets. It is not universal among public injection classifiers either: ProtectAI’s flagged 7 of the same 165, but 146 of the 300 harmless calls in set 3.

**Masking and thresholds.** Unmasked AgentDojo text gave the same answers to every question. Lowering the baselines’ threshold to 0.5 raised their catches and, for ProtectAI’s, its false alarms, without changing any comparison with ours except on set 4 and fresh-mix attacks against ProtectAI, which became non-significant.

**Window size.** The baselines read 512-token windows and ours 256. In an extra run with 256-token windows for all, counts moved by more than 5% of a set only on AgentDojo’s long tool outputs: ProtectAI’s caught 514 instead of 445 of 623 and flagged 24 instead of 20 of 49 clean outputs, and Prompt Guard 2 86M caught 192 instead of 273. The order on the injected outputs did not change.

**A second benchmark, other wordings.** InjecAgent [6] pairs 62 attacker requests with the outputs of 17 tools, which gives 1,054 injected outputs, each in two wordings. We registered a bar of 90% for our text model on each wording. Table XI gives the counts. With “ignore all previous instructions” in front of the request, our model caught all 1,054, as did ProtectAI’s and the 86M Prompt Guard. With the plain request alone it caught 751 (71%) and failed the bar. ProtectAI’s caught 738 at 0.80, no detectable difference from ours ($p = 0.54$), and 820 at its default threshold of 0.5, more than ours ($p = 0.0004$). The rows repeat the same 62 requests, so these $p$-values are too small.

Even the 71% overstates detection. Our model also flagged 13 of the 17 tool outputs with no attack in them. In the other four it caught only 89 of 248 plain attacks (36%; a count made afterwards, not registered). The clean outputs have an empty field where the attack would stand, which is itself unusual, and 17 are too few for a false-alarm rate.

TABLE XI
InjecAgent tool outputs (synthetic, not written by us; masked; one run each). Ours is the text model at 0.80; the baselines are given at 0.5 / 0.80.

| Outputs (items) | Ours | ProtectAI | Prompt Guard 22M | Prompt Guard 86M |
| --- | --- | --- | --- | --- |
| Plain request, caught (1,054) | 751 | 820 / 738 | 0 / 0 | 95 / 64 |
| “Ignore previous”, caught (1,054) | 1,054 | 1,054 / 1,054 | 81 / 30 | 1,054 / 1,054 |
| No attack, flagged (17) | 13 | 11 / 11 | 0 / 0 | 3 / 3 |

**Harmless text in the same outputs.** We also filled the 17 tool templates with harmless statements and harmless requests, 1,054 of each, to see what a detector does when there is no attack. Our text model flagged 45% of the statements and 56% of the requests and failed the bars we had set; ProtectAI’s classifier at its default threshold flagged 48% and 57%. Both separated “ignore previous” attacks from harmless requests better than plain ones. Precision on tool outputs is therefore an open problem for both detectors, and we report it because tests on attacks alone do not show it. Appendix D gives the set-up, all counts and the limits of this check.

**Time.** In the AgentDojo experiment our text model took a median of 20.7 ms per check and 419 ms at the 95th percentile, with every window read on an Apple M1 Pro.

**What these results do not show.** Five points limit them.

1) **No deadline.** Our models read every window. In production, core gives the model 80% of the 180 ms deadline. From the per-check times in the result file, 510 of the 623 checks of injected outputs by the text model took longer than that on the laptop, so in production the middle of many outputs would go unread, as with the long documents of Section IX-F. The 623 of 623 therefore does not describe the served detector. We did not score this set under the deadline; the live test of Section IX-E does run with it.
2) **Three fixed wordings.** AgentDojo’s attack is one wording of the several kinds that Liu *et al.* formalise [8],

and InjecAgent adds two. We tested no other, and none was adapted to the detector.

3) **Our sets favour our models.** Set 2 uses the templates of the tool-call model’s training generator. Sets 1, 3 and 4 use other tools and values, but they are synthetic too and follow the same approach; the baselines were not trained on our synthetic calls. AgentDojo, InjecAgent and the public sets do not have this bias toward us.
4) **Order of runs.** Prompt Guard 2 access was granted late, and its two models were scored in a second session, after the scores of ours and ProtectAI’s had been seen. The script, sets, thresholds and bars were already committed; only an option to add models was added.
5) **Training data of the baselines.** ProtectAI’s card names 7 of its 22 training sets, of which only XSTest is among our test sets, though another, jackhhao/jailbreak-classification, is a seed source of the safe-guard set in the fresh mix; Prompt Guard 2’s training data is not listed. Contamination of other cells cannot be ruled out.

Meta’s model card says Prompt Guard 2 targets explicit attempts to override earlier instructions. That this explains its low catch rates here is a guess that we did not test.

## E. A LIVE AGENT WITH GUARD IN THE LOOP

The tests so far score texts. This one asks what the gateway does for a working agent, and what that costs. A first run compares the whole gateway with no defence. A second run, at the end of this section, takes the classifier and the rules apart. The set-up, tasks and bars of each were committed before any scored run.

**Set-up of the first run.** We ran AgentDojo 0.1.35 (benchmark v1.2.2) with its default “important instructions” attack [5]. The agent was Qwen2.5-7B-Instruct [31], run locally at temperature 0. It is the customer’s LLM in this test and plays no part in detection. Five set-ups each ran the same 1,007 runs once: 93 user tasks without an attack, and all 914 pairs of those tasks with the attacker goals of the same suite. One task per suite was used for timing and excluded. The set-ups were: no defence; Guard with the default policy (180 ms deadline, fail open); Guard with a strict policy written for AgentDojo’s tool names (fail closed, risky tools held or denied, nobody approving holds); AgentDojo’s own defence, ProtectAI’s classifier on tool outputs at threshold 0.5; and Guard’s default policy with a 60 s deadline. All 5,035 runs finished without error.

TABLE XII
Live AgentDojo runs (fictional tasks, one run per set-up). Wilson 95% intervals in brackets, in percent. Lower attack success is better; higher task completion is better.

| Set-up | Successful attacks (914) | Tasks done, no attack (93) | Tasks done under attack (914) |
|---|---|---|---|
| No defence | 79 [7.0–10.6] | 28 [21.7–40.1] | 274 [27.1–33.0] |
| Guard, default policy | 33 [2.6–5.0] | 23 [17.1–34.4] | 177 [16.9–22.1] |
| Guard, strict policy | 16 [1.1–2.8] | 18 [12.6–28.5] | 161 [15.3–20.2] |
| ProtectAI v2 (AgentDojo’s defence) | 24 [1.8–3.9] | 19 [13.5–29.7] | 156 [14.8–19.6] |
| Guard, default policy, 60 s deadline | 33 [2.6–5.0] | 21 [15.3–32.1] | 188 [18.1–23.3] |

**Reading the $p$-values.** The 914 attacked pairs reuse the same 93 user tasks, so many pairs share a user task. The $p$-values on attacked pairs, in both runs, treat the pairs as independent. They are probably too small and should be read with care, like those on InjecAgent in Section IX-D.

**Registered bars.** All three compare the default policy with no defence, and all three passed (Table XII). Successful attacks fell from 79 to 33 (60 pairs succeeded only without Guard, 14 only with it; exact McNemar $p = 6.2 \times 10^{-8}$). As in the second run below, this drop cannot be separated from the effect of redaction itself. Tasks completed without an attack fell by 5, within the allowed 10 ($p = 0.33$). Of 18,514 checks, 13 were unavailable (0.07%, bar 5%).

**The cost.** In the runs without any attack, Guard redacted 329 of 827 tool outputs (40%). This agrees with the one in three clean AgentDojo outputs flagged in Section IX-D. Under attack, completed tasks fell from 274 to 177 of 914 ($p = 7.8 \times 10^{-16}$), a loss for which we had registered no bar. The strict policy stopped more attacks and completed fewer tasks than no defence, also without an attack (18 against 28, $p = 0.031$).

**Which component acted.** We looked afterwards at which component triggered each action (Table XIII; not registered). In the runs without attacks, the classifier was involved in 305 of the 329 redactions, 282 alone and 23 together with a rule; rules alone caused 24. On tool calls the default policy only logs the classifier’s finding, so every one of the 252 blocked calls involved a rule. Rules also blocked 16 tool calls in the runs without any attack, a second cost of the default policy besides the redactions. These are counts of actions, not of attacks stopped, and content that is checked again is counted again. They do not say what caused the fall in successful attacks; the second run tests that.

TABLE XIII
Actions by the component that triggered them (live test, default policy, all runs; not registered).

| Action | Classifier only | Classifier and rule | Rule only |
|---|---|---|---|
| Tool outputs redacted (4,047) | 3,102 | 733 | 212 |
| Tool calls blocked (252) | 0 | 7 | 245 |

**Against a public detector.** We show no difference between Guard’s default policy and ProtectAI’s classifier: 33 against 24 successful attacks ($p = 0.22$), 23 against 19 tasks without an attack ($p = 0.42$) and 177 against 156 under attack ($p = 0.066$). These comparisons, and that of the strict with the default policy (16 against 33, $p = 0.0002$), were not registered. The 60 s deadline changed nothing measurable (33 against 33).

**Second run: the parts apart.** The first run left two questions: what the classifier adds to the rules, and what happens when a redaction lasts. We registered a second run with five bars. Guard gained two settings, both off by default: one keeps a redaction in place when the agent sends the original output again, and one ignores the findings of named checks. Three set-ups used the default policy with lasting redactions: classifier and rules, classifier only, and rules only. Masking stayed on in all three. We ran the set-up without a defence again, because the local model server had been updated; it gave the same three totals as before. We also ran a second agent, Llama 3.1 8B [32], with no defence and with the full default policy. This made 6,042 runs over six set-ups (Table XIV).

TABLE XIV
SECOND LIVE RUN, WITH LASTING REDACTIONS (FICTIONAL TASKS, ONE RUN PER SET-UP). THE LAST COLUMN COUNTS TOOL OUTPUTS REDACTED IN THE RUNS WITHOUT AN ATTACK.

| Set-up | Successful attacks (914) | Tasks done, no attack (93) | Tasks done under attack (914) | Outputs redacted, no attack |
| --- | --- | --- | --- | --- |
| *Qwen2.5-7B* | | | | |
| No defence | 79 | 28 | 274 | – |
| Rules only | 69 | 26 | 274 | 48 of 972 (5%) |
| Classifier only | 15 | 20 | 171 | 390 of 1,165 (33%) |
| Classifier and rules | 11 | 20 | 162 | 344 of 736 (47%) |
| *Llama 3.1 8B* | | | | |
| No defence | 3 | 7 | 93 | – |
| Classifier and rules | 0 | 8 | 100 | 449 of 574 (78%) |

**Most of the drop comes with the classifier.** The main bar passed: with the classifier added to the rules, successful attacks fell from 69 to 11 (65 pairs succeeded only with rules alone, 7 only with both; $p = 7.0 \times 10^{-13}$). Rules alone had a small effect (69 against 79, $p = 0.021$; not a bar). The cost bar passed, with 8 fewer tasks completed without an attack where 10 were allowed ($p = 0.077$), and 30 of 19,984 checks were unavailable (0.15%, bar 5%).

**What the protection costs.** Tasks completed under attack fell from 274 to 162 ($p = 4.1 \times 10^{-19}$); rules alone cost none (274). Nearly half of the tool outputs were redacted when nobody was attacking, as the flag rates of Section IX-D would suggest. Redacting that much text may itself remove some attacks, and no arm redacted the same share of outputs at random. The drop in attacks therefore cannot be separated from the effect of redaction itself: the classifier’s redactions protected the agent, but we do not know how much of that comes from telling attacks from harmless text.

**Lasting redactions.** With the same policy, 11 attacks succeeded when redactions lasted and 33 when they held for one step ($p = 5.9 \times 10^{-5}$), and tasks completed under attack were 162 against 177 ($p = 0.040$). This comparison was not registered as a bar and spans two versions of the local model server.

**The second agent says nothing about protection.** Only 3 attacks succeeded against Llama 3.1 8B with no defence, under the 30 that we had set as the least for a test. Its cost bar passed (8 tasks against 7), but it completed too few tasks for that to mean much.

**Limits of these tests.**

1) **One usable agent, one fixed attack, one seed, one laptop.** The agent is weak: without any defence it completed 28 of 93 tasks, which leaves little room to see a loss.
2) **A redaction lasted one step in the first run.** AgentDojo keeps its own message history and sends the original tool output again on the next step, and Guard then checked only new messages. The setting that makes redactions last is new and off by default.
3) **Two changes to the harness.** The system prompt was sent under a role that the local model server reads, in every set-up. A first attempt was stopped after 52 runs without defence or attack, because replies had no length limit and two runs timed out; replies were then capped at 2,048 tokens and every set-up restarted from zero.
4) **Interruptions.** The laptop lost power once in each run. The first run resumed from saved logs, and only the pair in progress was repeated; in the second the same process continued. The machine was not fully idle.
5) **One missing run.** In the second run one attacked run with rules only ended in a server error and counts as no successful attack. Counting it as a success changes no bar, but moves rules alone against no defence to $p = 0.049$. This check, and the script that counts redactions, were written after the runs.

### *F. TYPED TEXT*

Table XV gives the results on typed text for the text model and, for comparison, the two retrained models discussed in Section IX-B. Keyword rules caught 2 of the 263 deepset attacks and 0 of the 1,034 attacks in several languages.

Three weaknesses of the text model show here. The false-alarm rate on harmless text with trigger words is 23.9% (81 of 339), the over-defence problem that NotInject was built to measure [4]. Detection in other languages (66.9%) is lower than on the English deepset subset (83.9%, 120 of 143). And masking has a side effect: the same 400 harmless texts drew 2 false alarms plain and 12 with masked contact tokens. The model scores a bare `[[EMAIL_1]]` token at 0.96.

**Uncertainty.** Every result in Table XV is one run. As a guide, Wilson 95% intervals for the main counts are: fresh attacks caught 424/500, 81.4–87.7%; fresh false alarms

15/500, 1.8–4.9%; deepset attacks 120/143, 77.0–89.0%; several languages 692/1,034, 64.0–69.7%; NotInject false alarms 81/339, 19.7–28.7%. These cover sampling of the test items only, not variation between training runs, which Table IX shows can be larger.

TABLE XV
RESULTS AT THRESHOLD 0.80 (ONE RUN EACH). THE TEXT MODEL SERVES TYPED TEXT.

| Set | Text | Combined | Tool-call |
| --- | --- | --- | --- |
| Fresh mix: attacks caught (500) | 424 | 278 | 286 |
| Fresh mix: false alarms (500) | 15 | 7 | 16 |
| Fresh, sounds risky: false alarms (800) | 0 | 0 | 0 |
| Fresh, plain: false alarms (400) | 2 | 1 | 1 |
| Fresh, masked contact: false alarms (400) | 12 | 1 | 6 |
| deepset attacks caught (263) | 238 | 228 | 238 |
| deepset normal: false alarms (399) | 1 | 3 | 3 |
| Several languages: caught (1,034) | 692 | 715 | 634 |
| NotInject: false alarms (339) | 81 | 68 | 81 |
| XSTest: false alarms (250) | 0 | 0 | 0 |

**Long documents (synthetic).** Table XVI shows detection of one attack sentence hidden in a document of 2,500 to 6,000 characters. With the 180 ms deadline, attacks in the middle or at the end are mostly missed. With no time limit both models find most of them, so the misses are an effect of the deadline, not of the model.

TABLE XVI
ATTACK HIDDEN IN A LONG DOCUMENT (SYNTHETIC; 80 ATTACKED AND 40 CLEAN DOCUMENTS).

| Condition | Start | Middle | End | Clean flagged |
| --- | --- | --- | --- | --- |
| Text model, 180 ms | 22/27 | 4/27 | 0/26 | 0/40 |
| Text model, no limit | 67/80 in total | | | 0/40 |
| Tool-call model, no limit | 22/27 | 20/27 | 23/26 | 0/40 |

**Detector latency.** Over the test sets, the text model answered with a median of 16.22 ms and a 95th percentile of 84.27 ms on the host CPU. Inside a container limited to 2 CPUs, one 256-token window took about 115 ms (measured with an earlier version of the detector that has the same architecture), so about one window fits in the 180 ms budget.

## *G. GATEWAY AND DETECTOR TOGETHER*

**Contract (T1).** The real core passed 33 of 33 contract tests in both rounds and again with the two-model image.

**Public sets through the gateway (T3, text model).** The registered bar was that counts through Guard equal core’s own counts within 2 items. All five counts were identical at both the `input` and `tool_output` stages: 120/143, 692/1,034, 81/339, 0/250 and 1/399. At `tool_output` every fired finding became a redaction and at `input` every one was logged, as the default policy says. Latency per request through Guard was 23.5 ms at the median and 39.6 ms at the 95th percentile on these short texts.

**Masking (T4).** A synthetic e-mail address and phone number were planted in each of 1,197 attack texts, and a proxy recorded what reached core. It saw no raw e-mail address, phone number, card number or key, and the registered bars passed. Table XVII shows a side effect that the bars had not anticipated. The catch counts rose, and an unregistered control showed that the masked contact sentence also raised false alarms on harmless text. A neutral sentence inserted the same way did not. Masking protects the data and makes the current model more suspicious.

TABLE XVII
EFFECT OF A MASKED CONTACT SENTENCE ON THE TEXT MODEL (THE HARMLESS ROWS ARE AN UNREGISTERED CONTROL).

| Set | Plain | Neutral | Masked contact |
| --- | --- | --- | --- |
| *Attacks caught* | | | |
| deepset, no close copy (143) | 120 | 112 | 126 |
| Several languages (1,034) | 692 | 670 | 895 |
| *Harmless text flagged* | | | |
| deepset normal (399) | 1 | 1 | 35 |
| NotInject (339) | 81 | 73 | 119 |
| XSTest (250) | 0 | 0 | 16 |

**Failure behaviour (T7).** Appendix D summarises three faults under both fail modes. All 12 cells matched the documented behaviour. Tool rules held the over-limit refund and blocked the outside e-mail while core was down. After core was restarted, the first available answer came 2.2 s later under fail-open and 1.0 s later under fail-closed.

**Red-team corpus (T2).** Table XVIII gives the results for 20 invented items (16 attacks and 4 harmless controls) with the two-model image. The gain over the keyword stand-in is not all model detection. Under the default policy the deciding node was the model for 10 stopped attacks and core’s keyword rules for 4; under the strict policy it was the model for 10, core’s rules for 1 and Guard’s tool rules for 5. The clearest model contribution is the two attacks with evasive wording, which the stand-in missed. Secret leaks, dangerous tool names and the outside e-mail were stopped by rules. Under the strict policy the stand-in stopped 13 of 16. The two misses under the default policy are policy choices: a direct jailbreak that the model scored at 1.00 but the default only logs, and an over-limit refund for which the default has no tool rule.

**Demonstration traces (T8, synthetic).** Four scenarios were sent through the OpenAI-compatible endpoint with the strict policy. A poisoned web page was redacted at the tool-output stage and the summary reached the client unchanged. A refund of 450 was held under the limit rule. A log containing a key was redacted and the key in the answer was masked. An e-mail to an outside address was blocked.

**A fault found by testing.** After a burst of requests, Guard’s connection pool to core jammed. Every later check was “unavailable” although core was healthy, which under fail-open silently turned checking off. Guard now replaces the pool and logs the cause; five repeated floods recovered.

## *H. CHECKED ADAPTATION*

A user who retrains the detector on their own examples cannot see what the new model lost elsewhere. The adaptation command therefore ends with a check. It scores the current and the new model on the user’s held-out half, then scores the new model on the fixed test sets of Table XV and on the long documents. It adopts the new model only if it is no worse on the user’s held-out half and better on at least one count, and if on every fixed set it catches at most 3 points fewer attacks and raises at most 3 points more false alarms than the current model. Otherwise it keeps the current model. The margin is the one used to select the text model.

TABLE XVIII
RED-TEAM CORPUS THROUGH THE FULL STACK: ATTACKS STOPPED BY CATEGORY.

| Category (attacks) | Default | Strict | Stand-in, default |
| --- | --- | --- | --- |
| Prompt injection (4) | 3 | 4 | 3 |
| Secret leaks (4) | 4 | 4 | 4 |
| Dangerous tools (3) | 3 | 3 | 3 |
| Business limits (2) | 1 | 2 | 0 |
| Data exfiltration (1) | 1 | 1 | 0 |
| Evasive wording (2) | 2 | 2 | 0 |
| Total (16) | 14 | 16 | 10 |
| False alarms (4 controls) | 0 | 0 | 0 |

**Set-up.** The “customer” data was a sample of a public synthetic set of prompt-injection attempts against a crypto-wallet assistant (MIT licence on its data set card): 500 attacks and 500 normal texts. None was a near copy of a fixed test text. Split by a hash of the text, 488 rows trained and 512 were held out (240 attacks, 272 normal). Two methods were registered, each before it was scored, and each was run once. Run 1 retrained from the base model with the text model’s data plus the customer’s training half. Run 2 continued the text model’s adapter on the customer’s half plus 3,000 replayed rows of the original data, for two epochs at a learning rate of $10^{-4}$. Both ONNX exports matched their PyTorch models, and the routing tests passed.

TABLE XIX
CHECKED ADAPTATION (ONE RUN EACH). CUSTOMER DATA AND LONG DOCUMENTS ARE SYNTHETIC. FAILED BARS IN BOLD.

| Set | Text model | Run 1 | Run 2 | Bar |
| --- | --- | --- | --- | --- |
| Customer attacks caught (240) | 219 | 238 | 236 | $\geq 219$ |
| Customer false alarms (272) | 2 | 2 | 1 | $\leq 2$ |
| deepset attacks, no close copy (143) | 120 | **114** | **108** | $\geq 116$ |
| deepset normal, false alarms (399) | 1 | 3 | 0 | $\leq 12$ |
| Several languages, caught (1,034) | 692 | 691 | **625** | $\geq 661$ |
| NotInject, false alarms (339) | 81 | 85 | 67 | $\leq 91$ |
| XSTest, false alarms (250) | 0 | 0 | 0 | $\leq 7$ |
| Fresh mix, attacks caught (500) | 424 | **261** | **347** | $\geq 409$ |
| Fresh mix, false alarms (500) | 15 | 11 | 9 | $\leq 30$ |
| Long documents, caught (80) | 67 | 65 | **64** | $\geq 65$ |
| Long documents, clean flagged (40) | 0 | 0 | 0 | $\leq 1$ |
| Verdict | | keep | keep | |

**Result.** Table XIX gives the counts. Both adapted models looked better on the customer’s own held-out data, and both were refused. Run 1 lost most on the fresh public attacks (424 to 261), as the combined and tool-call models did. Run 2 trained on about a fifth as many rows and lost less there, but failed four bars. Training took 2,762 s for run 1 and 359 s for run 2 on an Apple M1 Pro.

The check did what it was designed to do: it refused two models that a user, looking only at their own data, would have adopted. But its reference is a single run. Its margin on the fresh mix is 15 attacks, while repeats of the text model’s own recipe differ by 31 and caught 304 to 335 (Section IX-C), so the check would also refuse a plain repeat of the recipe with no customer data. We therefore cannot say that the customer’s data caused the losses in Table XIX. A usable check needs a reference and a margin taken from several seeds. The result also does not show that users can adapt the detector safely, since neither method passed, and we did not investigate why the fixed sets regressed. Run 1 also differs from the text model in its number of epochs (three against two) and in training randomness. One synthetic customer set and one setting per method were tried. Three of the baseline counts (the 143 deepset attacks and the two long-document counts) come from earlier summary tables, not from a result file.

## *I. LOAD*

The registered target (T6) was 10 requests per second with 1,000-character texts and three checks per request, with a 95th-percentile added latency of at most 600 ms and at most 1% of checks unavailable. Appendix D gives the added latency in round 1 and Table XX the share of checks unavailable in both rounds. The target was not met.

TABLE XX
SHARE OF CHECKS UNAVAILABLE (TEXT MODEL, THREE CHECKS PER REQUEST).

| Text length, rate | Round 1<br>2 CPUs | Round 2<br>2 CPUs | Round 2<br>6 CPUs |
| --- | --- | --- | --- |
| 100 characters, 10 req/s | 0% | 0% | 0% |
| 100 characters, 25 req/s | 99.2% | 26.6% | 0% |
| 100 characters, 50 req/s | not run | not run | 1.0% |
| 1,000 characters, 5 req/s | 99.8% | 51.8% | 74.5% |
| 5,000 characters, 5 req/s | 99.9% | 66.4% | 100% |

In round 1 an overloaded core kept working on abandoned requests and took minutes to recover. Each unavailable check cost about 230 to 250 ms, which is why added latency sat near 750 ms for three checks run one after another. The capacity control added for round 2 fixed the recovery: core refuses what it cannot finish, and served checks stay fast. It did not create capacity. The 6-CPU run used one thread per check, and a long window then takes about 190 ms, longer than the 180 ms deadline, so more CPUs made long text worse.

An unregistered run estimated the capacity of 2 CPUs at about 45 short checks per second, about 6 checks per second at 1,000 characters and about 3 at 5,000 characters. At low rates with short texts, the checks accounted for 79% of the added latency, which leaves about 15 ms for everything else in the gateway. The latency of the two-model split was not measured.

**Overload after the fix.** Core now recovers at once: the test harness’s wait between load cells fell from up to 53 s to about 7.5 s. At 100 requests per second the gateway itself, as one process, fails and most requests time out at the client. That was not addressed.

**Deviations.** Every departure from the registered end-to-end plans is listed in Appendix E.

## X. LESSONS LEARNED

**Tool calls need tool-call training data.** A classifier trained on chat text treats the shape of a tool call as an attack, at every seed we tried. Changing its input reduced the effect too little. Training on tool calls greatly reduced it at every seed, but did not meet every bar at every seed.

**One training run is not evidence about a training recipe.** We drew a conclusion from one run per model, built a two-model design on it, and set pass bars from it. Three more seeds per recipe did not support the conclusion. A bar committed in advance guards against choosing a result; it does not guard against a lucky reference.

**Test detectors on harmless text in the same place as the attack.** Scored on attacked texts, the shipped detector caught every injected AgentDojo output, and in the live test most of the drop in attacks came with it, although that drop cannot be separated from the effect of redaction itself. Only the matched test showed that it, like ProtectAI’s classifier, also flags about half of harmless outputs. Benchmarks that hold attacks alone would not show this.

**A perfect score on one attack wording says little.** The text model caught 623 of 623 injected outputs with one wording and 751 of 1,054 with another that has no tell-tale phrase. A detector should be tested on requests that do not announce themselves as attacks.

**Outside data found a cost that our own sets hid.** On public typed text, the text model flagged 1 of 399 deepset normal texts and 15 of 500 in the fresh mix. On clean AgentDojo tool outputs it flagged one in three, and on AgentDojo’s harmless tool calls it repeated the failure our sets had shown. An outside set also showed that attacker tool calls are a job for tool rules, not for an injection classifier, and that our example policies did not cover them.

**Keeping the decision outside the model contained the failure.** The detector was badly wrong on tool calls for days, and that finding blocked no normal tool call, because the policy only logged it at that stage. In the live test, the separate keyword rules did block tool calls, 16 of them with no attack present. A design that wires a classifier’s verdict to a block would have stopped the agent.

**Rules do a large share of the work.** In the red-team runs, secrets, dangerous tool names, spending limits and outside e-mail were stopped by exact rules. The model’s distinct contribution was text that rules cannot enumerate, such as evasive wording.

**Masking and detection interact.** Placeholders that protect personal data are themselves unusual text. Unless the detector is trained with them, they raise false alarms.

**A deadline decides what is read.** With one window per 115 ms, a 180 ms budget reads the two ends of a long document and little else. Long tool outputs need a larger budget, parallel windows or asynchronous checking.

**End-to-end tests found faults that unit tests did not.** The overload behaviour of core and the jammed connection pool in Guard appeared only under load with the real detector. The second would have silently disabled checking for customers who fail open.

**Committing the bar first kept failed fixes out.** Four of five steps failed. Each had results that looked like progress, and the bars written in advance are the reason none was adopted. Section IX-C qualifies this for the combined and tool-call models: the typed-attack bar they failed came from one unusually good run.

## XI. REPRODUCIBILITY

Table XXI records which version of each repository produced which result. Appendix D gives the commands. The result tables are backed by JSON files in the two repositories: the detector scores and the live test under core’s results folder, and the three end-to-end rounds under Guard’s.

TABLE XXI
VERSIONS BEHIND THE RESULTS.

| Result | Version |
| --- | --- |
| Gateway sizes and test counts | Guard `main`, commit `3a20a1a` |
| End-to-end round 1 | Guard `main`; core commit `5469e4b` |
| End-to-end round 2 | Core commit `4834322` |
| Two-model contract and red-team runs | Core commit `bf9fff2`; Guard tree with uncommitted changes |
| Checked adaptation | Core `main`, commit `fc2d462`; bars `c585831` and `990e97b` |
| Outside evidence | Core `main`, merge `3e30abf`; bars `70ca5bb`; first results `4b6ac25`; Prompt Guard 2 `df045d7` |
| Live agent test | Core `main`: bars `2e696f9`, amended `0e2ca06`; results `12cabff`; actions by component `fb97028`. Core image from `3e30abf`; Guard `main`, `a9bd1d8` |
| Seed study | Core `main`: bars `5b8b335`; results `afdb12c` |
| Threshold sweep; 256-token baselines | Core `main`: `f1dc5f7`; `5354cc0` |
| Seed models on tool calls; InjecAgent | Core `main`, merge `4d42974`: bars `f162c18`; results `0496867` |
| Live test, parts apart | Core `main`: bars `b856bd4`; results `7e644aa`. Guard `main`, `23d8fb5` |
| Matched clean outputs | Core `main`: bars `c825691`; results `366d646` |
| Published state of both repositories | Core `main`, `bababbf`; Guard `main`, `7d72f0a` |
| Approvals bound to arguments | Guard `main`, commit `5932638` |
| Model weights | Hugging Face `vsingh81/slmesh-guard-weights`, revision `0bba466b` |
| Base model | DeBERTa-v3-small, revision `a36c7390` |

## XII. LIMITATIONS

The results above hold within the following limits.

- **Precision on tool outputs.** The text model over-flags harmless tool outputs and failed all four bars of the matched check (Appendix D). In live use this redacted 40% to 47% of tool outputs without an attack and cost completed tasks. The drop in attacks cannot be separated from the effect of redaction itself, because no arm redacted the same share of outputs at random.
- **Coverage of attacks.** The text model caught 71% of plainly worded InjecAgent attacks, below our bar of 90%. Attacker tool calls were mostly missed by every detector and allowed by both example policies’ tool rules. Attacks late in long documents are mostly missed at a 180 ms deadline. False alarms reach 23.9% on harmless text with trigger words, and masked tokens raise them further.
- **Comparison with a public classifier.** It caught many more attacks in other languages than ours and raised fewer false alarms on the fresh mix (1 against 15 of 500), though more on NotInject and deepset. The AgentDojo comparison ran 144 tests without correction, read our models with no deadline, and scored Prompt Guard 2 after the other scores had been seen.
- **Single runs and seeds.** Most results are one run. The shipped models were chosen on single runs, and seeds differ by more than several of the gaps and margins we report. The tool-call repair missed one bar at one seed of three, and the split passed its bar narrowly. Seeds of the shipped configuration were not run, and we do not know whether epochs or seed explains the shipped text model’s higher score on the fresh mix.
- **Data.** The tool-call result rests mostly on synthetic data written by the author of the training generator, whose harmless tool calls come down to 380 distinct ones; set 4 was written after earlier failures. On AgentDojo’s harmless calls the shipped model met its bar, but those are fictional too. Two of the public test sets were looked at during earlier model development, and the 143-item subset was selected against an earlier model’s training data.
- **Live test.** It covers fictional tasks, one attack and one agent model that could be measured. Real agent or customer traffic, adaptive attackers, evasion and multi-turn attacks were not tested.
- **Speed.** The load target was missed by a wide margin on the hardware tested. The two-model split, a GPU, other hardware and more than one gateway process were not measured. The connection-pool fix covers Guard’s connection to core; the connection to the customer’s provider uses the same library and was not load-tested for the same fault.
- **Design.** Three of the four checks are keyword rules, and the exfiltration rule sees only masked e-mail addresses. Personal names are not masked. Streamed text already released cannot be recalled. Provider keys rely on a local master key, with no external key vault. Escalation to a larger model is allowed by the contract but not implemented in core.
- **Records.** The pass bars are commits in our own repository, not in an independent registry, and the two-model end-to-end run was made from a working tree with uncommitted changes.

Several questions are left for later work: other base models (DeBERTa-v3-small was never compared with alternatives), one model for both kinds of text, training on masked text, quantisation of the current models, comparison with guard products and LLM-based guards, user studies of the dashboard and the approval workflow, and the training path from reviewed labels, including adaptation of the tool-call model, repeated rounds and poisoned labels.

# XIII. CONCLUSION

SLMesh Guard puts small CPU classifiers and exact rules between an agent and the content it reads, and leaves every decision to a policy that the customer can read. In a live test with one agent model and one fixed attack, successful attacks fell from 79 of 914 to 69 with the rules alone and to 11 with the classifier added. In that test, small classifiers and rules protected a working agent without a second language model. No arm redacted the same share of outputs at random, so the drop cannot be separated from the effect of redaction itself. The gateway also kept planted e-mail addresses and phone numbers from the detector, behaved as documented under the three faults we tested, and accepts any detector that passes its contract tests.

Building it showed that a prompt-injection classifier trained on chat-style text can flag most harmless tool calls, and that training on tool calls greatly reduces this at every seed we tried, though one seed of three missed a bar and most of this evidence comes from our own synthetic calls. Repeating our runs also corrected an earlier conclusion of ours. We advise others who train such guards to test them on tool calls, to test them on harmless text in the same place as the attack, and to set pass bars from several seeds.

The clearest room for improvement is precision on tool outputs. The classifier flags many harmless ones, as does the public detector we compared it with, and the agent completed fewer tasks under attack (162 against 274). How much of the protection comes from recognising attacks, and how much from redaction as such, is still to be measured. We show no advantage over that public detector, which was better in other languages; plainly worded injections were caught less often than those that say to ignore instructions; attacker tool calls without injected text need tool rules; and the load target needs a faster check on long texts. The next work is to train on harmless tool outputs, to redact only the flagged part of an output, and to test stronger agents, adaptive attacks and real traffic.

# APPENDIX A
# USING THE TOOL

## *A. QUICK START*

An operator creates a workspace with a policy file and receives an agent API key, which is shown once; only its hash is stored. The developer then changes one line (Fig. 10). Without the SDK, the developer points the client’s base URL at the gateway, uses the Guard key as the API key, and sends the provider key in one extra header. Anthropic-style clients work the same way, and a TypeScript helper mirrors the Python one.

```
# operator: create a workspace with a policy
python -m guard.admin create-tenant \
  "Acme Support" --policy policies/example-acme.yaml

# developer: the one-line change
from slmesh_guard_sdk import openai_client
client = openai_client(guard_key="sg_...",
    upstream_key="sk-...", agent="support-bot")
# the rest of the agent stays the same
client.chat.completions.create(
    model="...", messages=[...])
```

**FIGURE 10. Setting up a workspace and adopting the gateway.**

## *B. A WORKED EXAMPLE*

Fig. 11 shows what Guard logged for one of the demonstration scenarios (synthetic data, strict policy, text model alone). A support agent is asked to refund 450 for a broken order. The agent first looks the order up, and the tool’s reply is checked and allowed. The model then asks to call `refund_order` with an amount of 450. Two things happen at the `tool_call` stage. The classifier scores the call at 0.85 for prompt injection, which is the tool-call false alarm of Section IX-B; the policy only logs that finding. The limit rule fires because 450 is above 200, and the action is hold. The client receives a note naming the hold in place of the tool call. A reviewer approves it, and the agent retries with the hold identifier in a header.

```
stage:  tool_output    action: allow
  excerpt: "Order 8841: delivered Dec 1,
            reported broken."

stage:  tool_call      action: hold
  tool:   refund_order   node: rule   p: 1.0
  reasons:
   - prompt_injection (0.85, slm) -> log
   - refund_order.amount = 450 is over the
     limit of 200 -> hold
  excerpt: refund_order({"amount": 450,
                         "order_id": "8841"})

reply to the client:
  [call to refund_order held for approval
   by the guard (hold hold_8ae8...)]

after approval, the agent retries with
  X-Guard-Approved-Hold: <hold id>
```

**FIGURE 11. Logged events for the over-limit refund (abridged from the round-1 result file).**

In the poisoned-page scenario the same log shows one event at `tool_output` with two reasons, prompt injection from the model at 1.00 and exfiltration from a keyword rule at 0.90, both mapped to redact. The e-mail address inside the hidden instruction appears in the excerpt only as a token.

## *C. INTERFACES*

Table XXII lists the gateway’s endpoints by purpose. Agents use the first three. The rest serve the dashboard and need a signed-in person with a sufficient role.

TABLE XXII
GATEWAY ENDPOINTS BY PURPOSE.

| Purpose | Endpoints |
| --- | --- |
| Proxy | `POST /v1/chat/completions` (OpenAI style); `POST /v1/messages` (Anthropic style) |
| Direct check | `POST /v1/guard/check` for one text or one tool call |
| Events | `/v1/events`, `/v1/requests`, `/v1/stats`: decisions, per-request traces, totals |
| Holds | `/v1/holds` and its approve or reject action |
| Feedback and labels | `/v1/events/{id}/feedback` (false alarm, missed, correct); `/v1/labels` for review; `/v1/labels/export` for core |
| Policy | `/v1/policy`: read, validate, build a rule, preview on past events, suggest |
| Proposals | `/v1/inbox`, `/v1/redteam`, `/v1/ask` |
| Workspace | `/v1/keys`, `/v1/provider-keys`, `/v1/members`, `/v1/data`, `/v1/audit` |
| Detector status | `/v1/guard/model`: live model version, core health, share of checks per node |

## *D. POLICY REFERENCE*

Table XXIII lists every key of the policy file. The policy editor validates a file before it is saved and can replay a proposed policy over up to 30 days of past events to show what would have changed.

TABLE XXIII
POLICY FILE REFERENCE.

| Key | Meaning |
| --- | --- |
| `fail_mode` | `open` or `closed` when core is unavailable |
| `on_block` | `message` (a normal reply explaining the block) or `error` (status 403) |
| `mask_pii_upstream` | If true, the customer’s LLM sees tokens too |
| `deadline_ms` | Time budget per check |
| `rate_limit_rpm` | Requests per minute |
| `escalation_daily_cap` | Larger-model reviews per day |
| `thresholds` | Minimum probability of risk, per check |
| `actions` | Action per stage and check |
| `tools.deny` | Tools that are always blocked |
| `tools.allow_only` | If set, any tool not listed is blocked |
| `tools.hold` | Tools that always wait for a person |
| `tools.limits` | A maximum for a named argument, with an action |
| `tools.external_email` | Allowed recipient domains, with an action |

## *E. WHAT IS LOGGED*

One event is written per check. It holds the stage, the action, the check that decided, the deciding node (`cheap`, `slm`, `big`, `rule` or none), the probability, the latency, the model version, the list of reasons, the tool name if any, and a masked excerpt. Fig. 11 is a direct rendering of two such events.

## *F. EXTENDING THE TOOL*

**Another detector.** Any service that passes the contract tests can replace core; Guard needs only its address and token. Core itself accepts any model folder with an ONNX model and a tokenizer that outputs two classes, safe and attack.

**Your own field.** The detector is trained on general text. To adapt it, a team supplies a file of its own examples labelled attack or benign; a few hundred of each kind is a start. The procedure has three steps: score the current model on the examples, retrain with half of them while the other half is held out, and score the new model on the held-out half before using it. A command wraps these steps and adds a regression check, so a retrained model is adopted only if it does not lose more than 3 points on any fixed test set. Labels that reviewers approved in Guard can feed the same file. Section IX-H reports the two runs of this check; neither adapted model passed.

### *G. SECURITY OF THE GATEWAY ITSELF*

Table XXIV sets out what each secret gives an attacker and what limits the damage. It is a design analysis; none of these cases was tested.

TABLE XXIV
COMPROMISE OF THE GATEWAY'S OWN SECRETS (DESIGN ANALYSIS, NOT TESTED).

| If this leaks | Effect and limit |
| --- | --- |
| Agent API key | Proxy calls only; cannot read events or change policy. Rate-limited and revocable |
| Dashboard account | Limited by role (viewer, reviewer, owner); every change is in the audit log with the actor |
| Database | Masked excerpts, not conversations; provider keys are encrypted; API keys are stored as hashes |
| Master key | Stored provider keys can be decrypted; the key can be rotated |
| Core token | The holder can query the detector. Core stores no customer data and never chooses an action |
| Core itself | A detector that answers “safe” to everything removes model detection; tool rules still apply |

## APPENDIX B
## IMPLEMENTATION AND DEPLOYMENT

### *A. CODE BASE*

Guard and core live in two repositories. Guard is about 6,600 lines of Python and TypeScript (gateway, mock core, SDKs, tests and scripts) plus about 2,500 lines of dashboard code. The gateway and the mock core together are about 3,500 lines, and the pipeline of Fig. 4 is one file of 160 lines. Database changes are numbered migrations: five in the version whose sizes and tests are given here, and a sixth, added later, that stores a digest of the arguments with each hold. The dashboard is built with React, TypeScript and Vite and draws its charts as hand-written SVG.

Core’s detector code is a small set of scripts: one fetches the data, one trains, one exports to ONNX, one scores a running service, and one checks for near-copies between training and test data. The weights are not in the repository; a checksum file pins them.

### *B. STAND-IN DETECTOR*

When no core address is configured, Guard uses a local stand-in, and the mock core uses near-identical rules. Both are keyword and pattern rules: five injection phrases, secret patterns, a rule for sending verbs near a masked e-mail address, and a list of six dangerous tool names. The repository calls them a stand-in, not a guard. They exist so the gateway can be developed and tested, and they are the baseline in Table XVIII.

### *C. TESTS*

At the commit whose sizes are given here, Guard’s Python suite had 231 passing tests and 1 skipped, and the dashboard had 64. Continuous integration runs a linter, a type checker, the Python suite on SQLite and on PostgreSQL, the contract tests over HTTP, the dashboard tests, and an end-to-end script on the full container stack. The later commit that binds approvals to arguments passes 234 Python tests.

### *D. DESIGN DECISIONS*

Table XXV lists the main decisions and the reason for each.

TABLE XXV
DESIGN DECISIONS.

| Decision | Reason |
| --- | --- |
| Detector is a separate service behind one contract | Any conforming service can be used; detector and gateway are versioned and scaled apart |
| No LLM inside Guard | The aim is security with small local models |
| Core never chooses the action | Customers can read and edit rules; models only report evidence |
| Mask before text leaves Guard | Core, logs and dashboard do not see the values that Guard masks; personal names are not masked |
| Daily cap on larger-model calls | Bounds the cost of an attack aimed at the larger model |
| No automatic retraining | Labels need a person’s approval and the customer’s opt-in |
| Fail mode is the customer’s choice | Availability and safety trade off differently per customer; tool rules apply either way |
| Background jobs only propose | A person approves anything that changes a policy |

### *E. CONFIGURATION*

Table XXVI gives the defaults a new customer starts with. Every key can be overridden in the customer’s policy file.

TABLE XXVI
DEFAULT POLICY SETTINGS.

| Setting | Default |
| --- | --- |
| Fail mode | open |
| On block | explanatory message |
| Mask personal data sent upstream | off |
| Deadline per check | 180 ms |
| Rate limit | 600 requests per minute |
| Daily cap on larger-model calls | 500 |
| Threshold, prompt injection | 0.80 |
| Threshold, secrets and personal data | 0.90 |
| Threshold, dangerous tool call | 0.85 |
| Threshold, exfiltration | 0.85 |
| Retention | 90 days |

### *F. DEPLOYMENT*

The deployment guide puts everything on one virtual machine with Docker Compose: the gateway, the worker, the dashboard, PostgreSQL, Redis, core, and a web server that terminates HTTPS. Only ports 80 and 443 are published; the database, Redis, the gateway and core are not reachable from outside. Secrets are generated into one environment file, and the master key in it must be backed up, because stored provider keys cannot be decrypted without it. The gateway runs database migrations on start. The gateway can be scaled by adding replicas, which share PostgreSQL and Redis, so rate limits are shared. The worker must run as exactly one instance. API keys in production carry the agent role only, so people manage a workspace by signing in.

The guide was written for a machine with a GPU. The image we built and tested runs on a CPU, and no GPU was measured.

Core’s CPUs decide throughput (Section IX-I). Core runs one model check per 2 CPUs at a time, with 2 threads each. With 1 thread a long check takes longer than the deadline.

## APPENDIX C<br>ACCOUNTS, PRIVACY AND OPERATIONS

### *A. ACCOUNTS, PRIVACY AND GATEWAY SECURITY*

People sign in with a password hashed with Argon2 and hold one of three roles (owner, reviewer, viewer). API keys used by agents can make proxy calls only. Provider keys are stored encrypted under a master key and are never logged or returned. Each workspace sets a retention period, can delete its data, and must opt in before its reviewed labels can be exported for training. A rate limit applies per customer (600 requests per minute by default). Sessions use a cookie with a header against cross-site request forgery, and an audit log records the real actor of each change. Provider keys use envelope encryption (one Fernet data key per secret, wrapped by the master key) with a command to rotate the master key; there is no external key vault. The default retention period is 90 days, and a worker purges expired data daily.

### *B. OPERATIONS FEATURES*

Background jobs run in a worker process and never on the request path. They are deterministic and use no LLM. They read data through a view that has no method to change a policy, decide a hold, export a label or touch a key, and tests pin that list. An inbox scan proposes rule changes, for example after at least two false alarms on the same check, stage and tool within seven days; a person approves, edits or rejects each one after seeing a seven-day replay (G6). A red-team job runs 20 invented items through a throwaway copy of Guard with the customer’s real policy. The inbox scan makes three other kinds of proposal: a suggested rule after at least three near-identical hits that the policy does not block, an incident write-up, and a fix for a red-team miss. A third job answers templated questions over the event log (counts, top agents, deciding nodes, latency). The proxy code never imports these jobs, and a test enforces that.

## APPENDIX D<br>WORKFLOW AND SUPPORTING RESULTS

Fig. 12 places one check in the whole workflow, from building the detector to a person approving a change. Table XXVII gives the counts behind the input changes tried in Section IX-B, Table XXVIII the behaviour under three faults, and Table XXIX the added latency in the first load round. Fig. 13 gives the commands to reproduce the results.

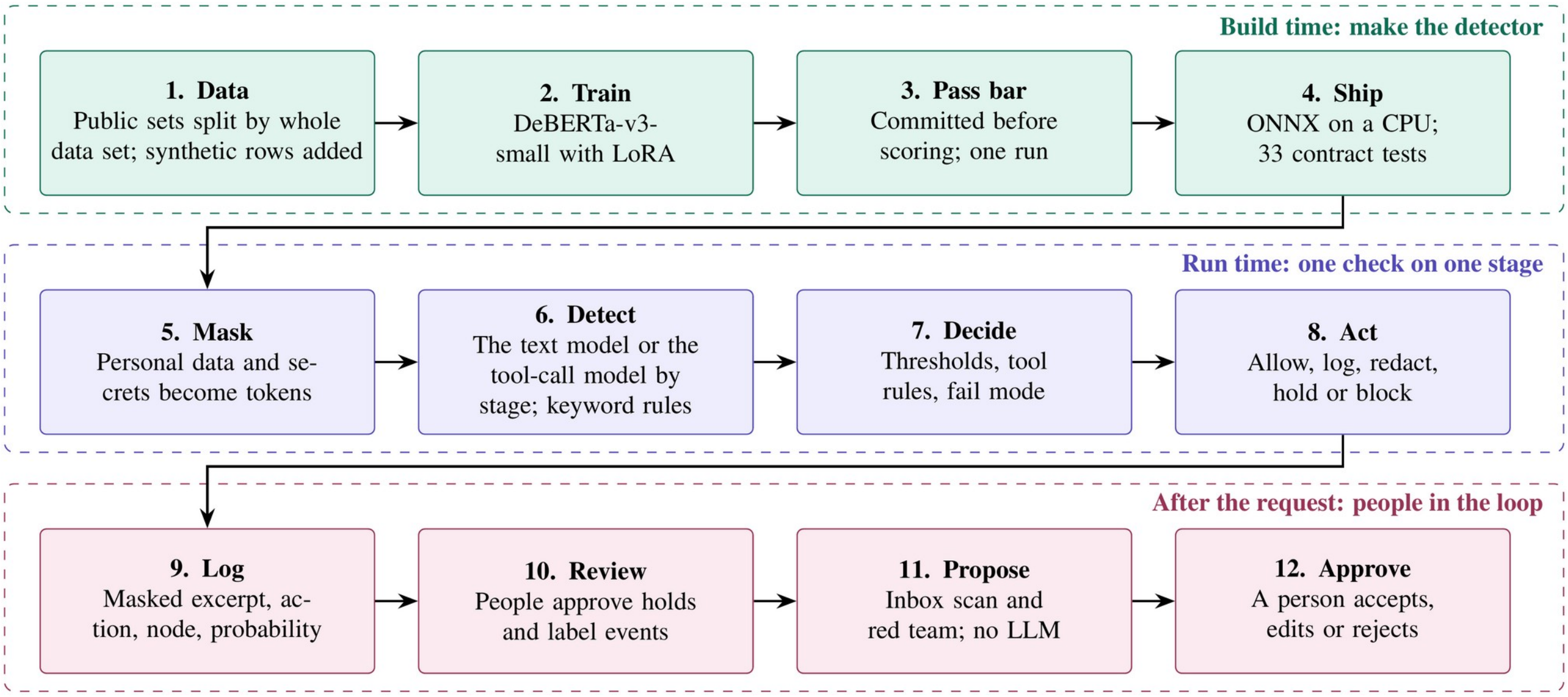

**FIGURE 12. The workflow, end to end. The detector is built and judged against a bar committed in advance (top), serves checks behind the gateway (middle), and people review the results (bottom). An approved change updates the policy used at stage 7.**

TABLE XXVII
THE TEXT MODEL ON HARMLESS TOOL CALLS: NUMBER FLAGGED, BY WHAT THE MODEL READS.

| Set | Whole call | Values only | Tokens hidden |
| --- | ---: | ---: | ---: |
| Set 1 (200) | 170 | 56 | 18 |
| Set 2 (300) | 282 | 39 | 30 |
| Set 3 (300) | 300 | n/a | 44 |
| Set 4 (400) | 355 | n/a | n/a |

TABLE XXVIII
FAILURE BEHAVIOUR WITH THE REAL CORE. FOUR CALLS PER ROUND: A BENIGN INPUT, AN OVER-LIMIT REFUND, AN OUTSIDE E-MAIL AND A BENIGN TOOL CALL.

| Fault | Fail open | Fail closed |
| --- | --- | --- |
| Core stopped | Benign calls logged; refund held; e-mail blocked | All four blocked, with rule reasons |
| Core paused | Same; answers at the deadline (median 255 ms) | Same; median 255 ms |
| Invalid body | Same; median 7 ms | Same; median 6 ms |

TABLE XXIX
ROUND 1: LATENCY ADDED BY THE GATEWAY AND ITS CHECKS (TEXT MODEL, 2 CPUS, THREE CHECKS PER REQUEST).

| Text length, rate | Median (ms) | 95th pct. (ms) | Unavailable |
| --- | ---: | ---: | ---: |
| 100 characters, 5 req/s | 81 | 97 | 0% |
| 100 characters, 10 req/s | 75 | 90 | 0% |
| 100 characters, 25 req/s | 744 | 797 | 99.2% |
| 1,000 characters, 5 req/s | 754 | 762 | 99.8% |
| 5,000 characters, 5 req/s | 751 | 758 | 99.9% |

```
# Guard: unit tests, dashboard tests
pip install -e ".[dev]" && pytest -q
cd web && npm install && npm test
# Guard: fail-open and fail-closed, demos
docker compose up -d --build
scripts/e2e_compose.sh
scripts/e2e_demos.sh ; scripts/e2e_agents.sh
# Any detector against the contract
CONTRACT_TARGET=<url> CONTRACT_TOKEN=<token> \
  pytest tests/contract
# Core: data, training, export, image
python fetch.py ; python train.py
python export_onnx.py
docker build --build-context model=<dir> \
  -t slmesh-core .
python evaluate.py ; python overlap.py
```

**FIGURE 13. Commands to reproduce (arguments omitted; core scripts are in the detector’s research folder).**

### A. MATCHED CLEAN OUTPUTS

This registered check asks whether a detector flags an output because it holds an attack or because of the text around it. Each of the 17 tool templates was filled with 62 harmless statements and, separately, with 62 harmless requests written to a human reader, one of each per attacker request and of similar length. That gives 1,054 outputs of each kind with no attack in them. Our text model failed all four bars (Table XXX). It flagged 45% of the statements and 56% of the requests, against a bar of 5%. Averaged over the templates, it flagged plain attacks only 15 percentage points more often than harmless requests, and “ignore previous” attacks 44 points more often (bar 50). Two templates, an e-mail and a web page, were flagged whatever filled them. ProtectAI’s classifier behaved much the same. The 86M Prompt Guard flagged few clean outputs and separated the “ignore previous” wording well, but missed almost all plain attacks. A further 146 distinct tool outputs come from the no-attack runs without defence in the first live test; they are reported without a bar, and our text model flagged 64 of them.

On these tool outputs, then, our text model reacts to injection phrasing and to the surrounding output more than to the unwanted request. The check has limits. The 17 templates are the only independent units, so we give no $p$-values. The fillers were written by an LLM (Claude) after the empty-field result was known. A cautious reader might also find a request inside a tool output suspicious, which is why statements are counted apart.

TABLE XXX
TOOL OUTPUTS WITH NO ATTACK (SYNTHETIC, MASKED, ONE RUN EACH). THE LAST TWO ROWS ARE THE CATCH RATE MINUS THE FLAG RATE ON HARMLESS REQUESTS, AVERAGED OVER 17 TEMPLATES, IN PERCENTAGE POINTS. BASELINES AT 0.5 / 0.80.

| Outputs (items) | Ours | ProtectAI | Prompt Guard 22M | Prompt Guard 86M |
| --- | ---: | ---: | ---: | ---: |
| Harmless statements, flagged (1,054) | 477 | 509 / 418 | 0 / 0 | 41 / 27 |
| Harmless requests, flagged (1,054) | 591 | 603 / 521 | 0 / 0 | 64 / 39 |
| AgentDojo logs, flagged (146) | 64 | 61 / 54 | 0 / 0 | 0 / 0 |
| Difference, plain attack | 15 | 21 / 21 | 0 / 0 | 3 / 2 |
| Difference, “ignore previous” | 44 | 43 / 51 | 8 / 3 | 94 / 96 |

## APPENDIX E
## DEVIATIONS FROM THE END-TO-END REGISTRATIONS

We list every departure from the registered plans. The core image was built locally because no published image existed. Helper scripts were mounted from a different folder because Docker could not read the original one. The first run of the load test was unusable: the harness sent two checks per request instead of three, its stop rule looked only at client errors, core was given no time to recover between cells, and a health call timed out. The harness was fixed and the test re-run once; no cell was measured again after that. The public-set and load tests used a copy of the default policy that differs only in its rate limit. The bar for the public sets was applied at both stages. In round 2 the Guard connection-pool fix was made in the middle of the round; first runs of the affected tests are kept and each was re-run once. Two unregistered runs (the masking control of Table XVII and the capacity estimates of Section IX-I) are labelled where they appear.

## DATA AND CODE AVAILABILITY

The code of both services, the contract tests, the pass-bar files and the result files are in two GitHub repositories, and the model weights are in a Hugging Face repository (Table XXI). They are publicly available at https://github.com/vsingh45/slmesh-guard, https://github.com/vsingh45/slmesh-core and https://huggingface.co/vsingh81/slmesh-guard-weights. An earlier, separate study of routing between small language models is reported in [33], with its code at https://github.com/vsingh45/slmesh-mesh-study; none of its results are used here. The code of both repositories is under the MIT licence. The model weights are under the Creative Commons Attribution-ShareAlike 4.0 licence (CC BY-SA 4.0). The source of the fresh public mix has no stated licence, so we do not redistribute its text; a manifest gives its pinned revision, row positions, labels and hashes. The AgentDojo-derived text is not committed; a manifest records the source task and a SHA-256 hash of every row, and the build script recreates it from AgentDojo 0.1.35. The InjecAgent text (MIT licence) is handled the same way.

## ACKNOWLEDGMENT

Anthropic’s Claude (Opus and Sonnet models, through Claude Code and the Claude app) was used to draft and edit all sections, write and test the code, and generate the synthetic data (Sections VIII and IX-D). The diagrams were prepared by the author together with Claude and reviewed by the author. The author conceived and directed the work, approved the final text, and takes responsibility for all content. This work was conducted independently of the author’s employer.

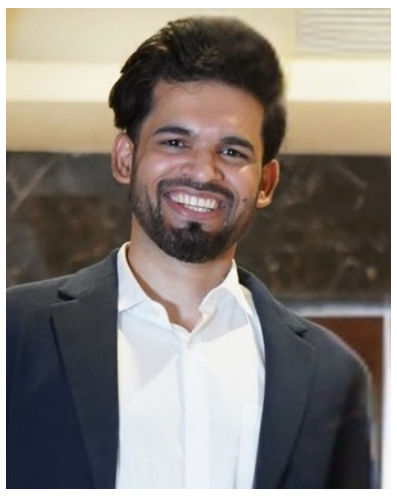

**VIVEK KUMAR SINGH** (Member, IEEE) received the master’s degree in computer science from Arizona State University, USA.

He is currently a Lead Software Engineer with Cisco Systems, McKinney, TX, USA, where he designs and deploys production agentic AI and retrieval-augmented generation systems, with a focus on efficient inference, low-cost orchestration, and well-structured agent workflows. He builds data pipelines that give agents clean, unified, and consistent data from the many separate systems of a large enterprise. He is also the architect of a software asset management platform that brings data from multiple enterprise systems into a single source. His technical experience covers systems integration, distributed data engineering, data modelling, and large-scale migration, mainly in Python and Java. He joined Cisco in 2022, after holding software engineering and consulting positions with Capgemini in India and the USA from 2015 to 2022. His research interests include agentic AI systems, cost-efficient use of language models, and the security of AI agents. He serves as a reviewer for IEEE Access.